\documentclass[a4paper,11pt]{article}
\usepackage{jheppub} 
\usepackage{graphicx}
\usepackage{amsmath} 
\usepackage{lineno}
\usepackage{bbm}
\usepackage{multirow}
\usepackage{orcidlink}

\newcommand{\eq}{\begin{eqnarray}}
\newcommand{\en}{\end{eqnarray}}

\title{\boldmath Partial fractioning and dimensional shift of angular integrals via linear algebra}

\author[a,b]{
  Iurii~A.~Anikin\orcidlink{00009-0005-0846-068X},}
\author[c,d,e]{Valery~E.~Lyubovitskij\orcidlink{0000-0001-7467-572X},}
\author[f]{Ekta~Rawat\orcidlink{0009-0006-6745-5394},}
\author[a,g]{Alexey~S.~Zhevlakov\orcidlink{0000-0002-7775-5917},}
\affiliation[a]{Bogoliubov Laboratory of Theoretical Physics,
  Joint Institute for Nuclear Research, 141980 Dubna, Russia}
\affiliation[b]{Moscow Institute of Physics and Technology (National
  Research University),
9 Institutskiy per., Dolgoprudny, Moscow Region, 141701, Russia}
\affiliation[c]{Institut f\"ur Theoretische Physik, Universit\"at T\"ubingen, 
Kepler Center for Astro and Particle Physics, 
Auf der Morgenstelle 14, D-72076 T\"ubingen, Germany}
\affiliation[d]{Millennium Institute for Subatomic Physics
  at the High-Energy Frontier (SAPHIR) of ANID, Fern\'andez Concha 700,
  Santiago, Chile}
\affiliation[e]{Department of Physics, Tomsk State University, 634050 Tomsk, 
Russia}
\affiliation[f]{Dr. B. R. Ambedkar National Institute of Technology,
  Jalandhar, 144008, India}
\affiliation[g]{Matrosov Institute for System Dynamics and 
	Control Theory SB RAS, Lermontov str., 134, 664033, Irkutsk, Russia}

\emailAdd{iuanikin@theor.jinr.ru}
\emailAdd{valeri.lyubovitskij@uni-tuebingen.de}
\emailAdd{ektarawat1505@gmail.com}
\emailAdd{zhevlakov@theor.jinr.ru}

\abstract{We present a purely algebraic framework for the reduction
  of multi-denominator angular integrals in $D = 4 - 2\varepsilon$ dimensions.
  By embedding the $n$ normalized external four-momenta into a non-degenerate
  Minkowski basis completed with auxiliary vectors, we derive two exact propagator
  identities directly from the temporal normalization $k^0 = 1$ and the massless
  on-shell condition $k^2 = 0$: a linear relation $\mathbf{1}^{\rm T} G^{-1} \Delta = 1$
  at fixed spacetime dimension $D$, and a quadratic relation
  $\Delta^{\rm T} G^{-1} \Delta = \rho_\perp^{(a)}$ connecting $D$ and $D+2$ dimensions
  ($\varepsilon \to \varepsilon - 1$). When the spatial parts of the external momenta
  are linearly dependent ($a = n-1$), the linear relation reproduces the rotationally
  invariant partial-fractioning lemma of Ref.~\cite{Lyubovitskij:2021ges} and provides
  closed-form expressions for all reduction weights in terms of Gram-matrix cofactors.
  When the spatial momenta are linearly independent ($a = n$) and partial fractioning
  at fixed $D$ is impossible, the quadratic relation combined with reflection symmetry
  eliminates numerator inverse propagators and yields explicit dimensional-shift and
  denominator-reduction recurrences without resorting to integration-by-parts (IBP)
  identities. We derive complete reduction formulas for all sectors up to $n = 4$
  denominators and prove that the formalism generalizes directly to an arbitrary
  number $N$ of external momenta, providing a first-principles algebraic proof
  of the general dimensional-shift identity.}

\begin{document}
\maketitle
\flushbottom

\section{Introduction}
\label{sec:intro}

Angular integrals arise naturally in the phase-space integration
of unobserved massless particles in $D=4-2\varepsilon$ dimensions.
They are a standard ingredient of perturbative QCD predictions
for inclusive and semi-inclusive observables, including
semi-inclusive deep-inelastic scattering (SIDIS)~\cite{Anderle:2012rq},
the Drell--Yan process~\cite{Altarelli:1979ub}, Higgs-boson
production and heavy-quark production.
They also appear in the analytic integration of subtraction
terms at next-to-next-to-leading order
(NNLO)~\cite{Somogyi:2011ir}.

The one- and two-denominator angular integrals have been known
for a long time~\cite{vanNeerven:1985xr,Beenakker:1988bq}.
Somogyi~\cite{Somogyi:2011ir} derived a Mellin--Barnes
representation of the angular integral with an arbitrary number
$n$ of denominators and arbitrary propagator powers in terms
of the $H$-function of several variables, and evaluated several
cases explicitly, including the massless three-denominator
integral.
In Ref.~\cite{Lyubovitskij:2021ges}, the angular measure was
normalized by the solid angle $\Omega_{D-4}$, which removes
the Euler--Mascheroni constant $\gamma_E$ from the
$\varepsilon$-expansion to all orders.
The same work formulated a rotationally invariant
partial-fractioning lemma.
Whenever the spatial parts of the external vectors satisfy
$\sum_{i=1}^n\lambda_i\boldsymbol{v}_i=\boldsymbol{0}$
with $\Lambda=\sum_{i=1}^n\lambda_i\neq0$, the product of
the corresponding propagators can be decomposed into a linear
combination of products with one propagator omitted.
Furthermore, the two-point splitting lemma introduced in
Ref.~\cite{Lyubovitskij:2021ges} allows a product of two
massive propagators to be decomposed into a linear combination
of products containing one massless propagator each.
Together with the results for the massless and single-mass
cases, this provides all-order expressions for two-denominator
angular integrals with arbitrary masses.

More recently, methods developed for multi-loop Feynman
integrals have been applied to angular integrals with three
or more denominators.
Smirnov and Wunder~\cite{Smirnov:2024pbj} applied expansion
by regions to a parametric representation of angular integrals,
obtained the leading small-mass asymptotics for two, three
and four denominators, and conjectured the general structure
of the collinear poles for arbitrary $n$.
Haug and Wunder~\cite{Haug:2024yfi} combined
integration-by-parts (IBP) recursion, mass reduction,
a dimensional-shift identity and differential equations
to evaluate three-denominator angular integrals with arbitrary
integer propagator powers and masses through
$\mathcal{O}(\varepsilon)$, identifying a contribution
proportional to a Euclidean Gram determinant and expressed
in terms of Clausen functions.
They also demonstrated that angular integrals with $n>3$
denominators can be reduced to integrals with at most three
denominators when the external vectors are confined to the
four-dimensional physical subspace.

Haug, Smirnov and Wunder~\cite{Haug:2025sre} derived
a Lee--Pomeransky-type representation, proposed general IBP
recursions and a dimensional-shift identity that lowers the
number of denominators at the cost of the shift $D\to D+2$,
and introduced a decomposition into branch integrals.
The dimensional-shift identity was established for $n\leq4$
and conjectured for arbitrary $n$.
Using these techniques, they computed four-denominator
angular integrals with arbitrary masses through
$\mathcal{O}(\varepsilon^0)$ and the massless
three-denominator integral to all orders in $\varepsilon$.
Mellin--Barnes techniques were also employed by Ahmed, Hasan
and Rapakoulias to evaluate angular integrals with three
and four denominators~\cite{Ahmed:2024pxr,Ahmed:2025yrx}.

Most recently, while the present work was being completed,
Ahmed, Hasan and Rapakoulias~\cite{Ahmed:2026sxb} proved
the dimensional recurrence and the collinear-pole conjecture
for unit propagator powers and arbitrary multiplicity.
They further established that, for timelike or null reference
vectors and arbitrary integer propagator powers, every Laurent
coefficient of the unrestricted angular integral is a
combination of multiple polylogarithms with algebraic arguments.
They obtained four-denominator results through
$\mathcal{O}(\varepsilon^5)$ in the massless case and
$\mathcal{O}(\varepsilon^4)$ in the single-mass case,
as well as the first results for five denominators.

Despite these advances, the connection between the geometrical
partial-fractioning approach of Ref.~\cite{Lyubovitskij:2021ges}
and the dimensional-shift relations of
Refs.~\cite{Haug:2024yfi,Haug:2025sre,Ahmed:2026sxb}
deserves further investigation.
As observed in Ref.~\cite{Haug:2025sre}, the dimensional-shift
identity reduces to a partial-fractioning identity when the
Euclidean Gram determinant of the spatial parts of the
external vectors vanishes.
This observation raises the question of whether both types
of reduction can be derived within a common framework
directly from the geometry of the external vectors and
the kinematic constraints on the integration momentum.

In the present work, we take up the algebraic approach of
Ref.~\cite{Lyubovitskij:2021ges} and develop a unified
reduction framework based on the Gram
matrix~\cite{Gram:1883,Byckling:1973} of the external and
auxiliary vectors.
We first consider $N\leq4$ fixed external momenta, of which
$n\leq N$ enter the denominators.
By completing the set of $n$ linearly independent normalized
external momenta with $4-n$ auxiliary vectors, we obtain
a basis of four-dimensional Minkowski space with Gram
matrix $G$.

Let $a$ denote the dimension of the spatial subspace spanned
by the spatial parts of the external vectors, and let $\Delta$
be the column of scalar products of the basis vectors with
the projection of $k$ onto the time direction and the $a$
resolved spatial directions.
The linear independence of the external four-vectors
restricts the spatial rank to two possible values,
$a=n$ and $a=n-1$.
Within this construction, the temporal normalization $k^0=1$
and the massless on-shell condition $k^2=0$ lead to two
fundamental propagator identities.

\begin{enumerate}

\item A \emph{linear relation},
$\mathbf{1}^{\rm T}G^{-1}\Delta=1$,
valid at fixed spacetime dimension $D$.
When the spatial parts of the external vectors are linearly
dependent ($a=n-1$), it reproduces the rotationally invariant
partial-fractioning lemma of Ref.~\cite{Lyubovitskij:2021ges}
and provides closed-form expressions for the normalized
weights $\lambda_i/\Lambda$ in terms of the cofactors of $G$.
For linearly independent spatial parts ($a=n$), the linear
relation becomes trivial, reflecting the absence of a
nontrivial partial-fractioning identity of this form.

\item A \emph{quadratic relation},
$\Delta^{\rm T}G^{-1}\Delta=\rho_\perp^{(a)}$,
where $\rho_\perp^{(a)}$ denotes the squared length of the
spatial component of $k$ orthogonal to the resolved directions.
Upon angular integration, this factor connects integrals in
$D$ and $D+2$ dimensions ($\varepsilon\to\varepsilon-1$).
Combined with orthogonal projection and reflection symmetry,
the quadratic relation allows us to eliminate single inverse
propagators in the numerator and derive explicit
dimensional-shift relations for angular integrals with unit
propagator powers in both spatial-rank cases.

\end{enumerate}

The use of a completed Gram matrix allows us to treat
linearly independent and linearly dependent spatial
configurations within the same framework.
In particular, the quadratic relation remains applicable
when the Euclidean Gram determinant of the spatial parts
of the external vectors vanishes ($a=n-1$).
In this case, it provides complementary dimensional-shift
relations whose coefficients depend on whether the omission
of an external vector preserves or lowers the spatial rank.

Finally, we extend the construction to an arbitrary number
$N$ of fixed external momenta by embedding the external
vectors in $\mathbb{R}^{1,M}$, with $M=\max(3,N-1)$.
For linearly independent spatial vectors ($a=n$), the Schur
complement of the auxiliary Gram block reduces to the negative
of the Euclidean Gram matrix of the spatial parts of the
external vectors.
We show that, upon numerator reduction, all contributions
with $n-2$ denominators cancel identically.
This cancellation leads directly to the general
$n$-denominator dimensional-shift identity conjectured in
Ref.~\cite{Haug:2025sre} and recently proved in
Ref.~\cite{Ahmed:2026sxb}, providing an independent
derivation based on elementary linear algebra and reflection
symmetry without invoking IBP identities.
In the resulting representation, the dimensional-shift
relation does not require division by the Minkowski Gram
determinant of the external vectors.

The paper is organized as follows.
In Sec.~\ref{sec:general_def} we define the general angular
integrals and review the partial-fractioning lemma of
Ref.~\cite{Lyubovitskij:2021ges}.
In Sec.~\ref{sec:general4} we decompose the $D$-dimensional
integration space into resolved, unresolved and evanescent
components and establish the dimensional-shift property
of $\rho_\perp^{(a)}$.
Section~\ref{sec:auxiliary_vectors_procedure} introduces
the auxiliary-vector completion, and
Sec.~\ref{sec:gram_relations} derives the linear and
quadratic Gram-matrix relations.
In Sec.~\ref{sec:reflection_numerators} we eliminate
numerator terms using reflection symmetry.
Section~\ref{sec:reduction_relations} presents explicit
reduction formulas for angular integrals with unit
propagator powers and $n\leq N\leq4$.
In Sec.~\ref{sec:general_N} we extend the formalism
to arbitrary $N$ and derive the general dimensional-shift
identity.
We conclude in Sec.~\ref{sec:conclusion}.
Explicit expressions for the Gram-matrix cofactors and
projection coefficients are collected in
Appendix~\ref{app:gram_cofactors}.
The equivalence of the linear relation and the
partial-fractioning lemma is demonstrated in
Appendix~\ref{app:lwz}, while the details of the
Schur-complement calculation for arbitrary $N$
are given in Appendix~\ref{app:schur_general_N}. Finally, Appendix~\ref{app:eps_expansions} collects the
$\varepsilon$-expansions of basic one-, two- and
three-denominator master integrals and discusses their
connection with the dimensional-shift relations derived
in the main text.

\section{Angular integrals in \texorpdfstring{$D$}{D} dimensions}
\label{sec:angular_integrals}

\subsection{General definition and the partial-fractioning lemma}
\label{sec:general_def}

\begin{figure}[htbp]
    \centering
    \includegraphics[width=0.55\textwidth]{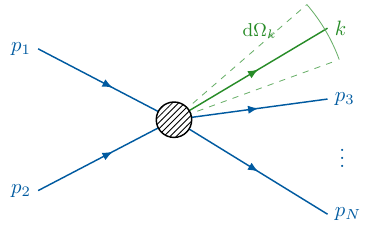}
    \caption{Schematic illustration of the phase-space kinematics
for the scattering process $p_1+p_2\to k_1+k_2+p_3+\ldots+p_N$,
after integrating out $k_2$ using the momentum-conservation
delta function $\delta^{(D)}(P-k_1-k_2)$.
The green arrow indicates the direction of the normalized
massless momentum $k=k_1/k_1^0$.}
    \label{fig:phase_space_int}
\end{figure}

We work in dimensional regularization in $D = 4 - 2\varepsilon$ dimensions.
Following Ref.~\cite{Somogyi:2011ir}, we consider the general situation
in which a massless momentum is integrated over its direction in a
fixed Lorentz frame, while a set of momenta $p_1,\ldots,p_N$ is held
fixed. Such angular integrations arise whenever the phase-space
integration over a massless particle is factorized into an integration
over its energy (or over invariants) and an integration over its direction.
The two-particle phase space considered in
Ref.~\cite{Lyubovitskij:2021ges} is the simplest example.

For definiteness, we consider the scattering process
$p_1+p_2\to k_1+k_2+p_3+\ldots+p_N$, where $k_1$ and $k_2$ are
the momenta of two massless particles. By momentum conservation,
the total momentum of the two-particle subsystem is
\eq
    P=p_1+p_2-\sum_{i=3}^{N}p_i=k_1+k_2\,,
    \qquad P^2>0\,.
    \label{eq:P_definition}
\en
Using the momentum-conservation delta function
$\delta^{(D)}(P-k_1-k_2)$, we integrate out $k_2$,
so that $k_2=P-k_1$. Throughout this work, we perform
the angular integration in the rest frame of $P$,
where $P=\sqrt{P^2}\,e_0$. The remaining on-shell constraint
\eq
    0=(P-k_1)^2=P^2-2\sqrt{P^2}\,k_1^0
\en
fixes the energies of both massless particles,
\eq
    k_1^0=k_2^0=\frac{\sqrt{P^2}}{2}\,,
    \qquad \vec{k}_1=-\vec{k}_2\,,
    \label{eq:P_rest_frame}
\en
leaving only the angular integration over the direction
of $k_1$, as illustrated in Fig.~\ref{fig:phase_space_int}.

Since the integrand considered below is homogeneous in $k_1$
and in each $p_i$, the overall normalization of these vectors
plays no essential role. Rescaling $k_1\to\lambda k_1$ or
$p_i\to\lambda_i p_i$ only produces an overall constant
factor~\cite{Somogyi:2011ir}. Without loss of generality,
we may therefore normalize the massless momentum $k_1$
to its energy and work with
\eq
    k:=\frac{k_1}{k_1^0}=\left(1,\vec{k}\right)\,,
    \qquad k^0=1\,,\qquad k^2=0\,,
    \qquad |\vec{k}|=1\,,
    \label{eq:k_normalization}
\en
so that $k$ is fully specified by a point on the unit sphere
in the $(D-1)$-dimensional space.
The angular measure
is normalized by the solid angle $\Omega_{D-4}$ of the $(D-4)$-dimensional
unit sphere,
\eq\label{eq:dOmegak}
\mathrm{d}\Omega_k = \frac{\mathrm{d}\Omega_{D-2}(k)}{\Omega_{D-4}} \,,
\en
where $\mathrm{d}\Omega_{D-2}(k)$ is the rotationally invariant
measure on the unit sphere $S^{D-2}$ swept out by $\vec{k}$
(denoted $\mathrm{d}\Omega_{d-1}(q)$ in Ref.~\cite{Somogyi:2011ir}).
This convention differs from that of Ref.~\cite{Somogyi:2011ir},
where the full $(D-2)$-dimensional solid angle is retained,
by an overall factor of $1/\Omega_{D-4}$. As demonstrated in
Ref.~\cite{Lyubovitskij:2021ges}, a key advantage of this normalization
is that it automatically absorbs the Euler--Mascheroni constant $\gamma_E$,
preventing it from appearing at any order in the $\varepsilon$-expansion.
The area $\Omega_{\nu}$ of the $\nu$-dimensional unit sphere is given
by~\cite{Sterman_1993}
\eq\label{eq:n_sphere_area}
\Omega_{\nu} = \frac{2\pi^{\frac{\nu+1}{2}}}
      {\Gamma\left(\frac{\nu+1}{2}\right)} =
      \frac{2^\nu\pi^{\frac{\nu}{2}}
        \Gamma\left(\frac{\nu}{2}\right)}{\Gamma\left(\nu\right)}
      = \frac{2(4\pi)^{\frac{\nu}{2}}\Gamma\left(1+\frac{\nu}{2}\right)}
      {\Gamma\left(1+\nu\right)} \,.
\en
In general, only a subset of the $N$ fixed external momenta
enters the angular integral. We denote the corresponding
normalized external momenta by $v_1,\ldots,v_n$, with
$n\leq N$, and assume that they are timelike or lightlike,
$v_i^2\geq0$, as in
Ref.~\cite{Somogyi:2011ir}.
The general angular integral is then defined as
\eq
  I_{j_1,j_2,\ldots,j_n}^{(m)}
  (v_1,\ldots,v_n,\varepsilon)
  =\int\mathrm{d}\Omega_k
    \prod_{i=1}^{n}\Delta_k(v_i)^{j_i}\,,
  \label{eq:master}
\en
where the superscript $m$ counts the number of massive
propagators, i.e., the number of normalized external momenta
$v_i$ with $v_i^2\neq0$.
The propagators are defined as
\eq
    \Delta_k(v_i)=\frac{1}{v_i\cdot k}\,,
    \qquad v_i^0=k^0=1\,.
    \label{eq:propagator_def}
\en
The propagator indices $j_i$ are integers, with negative
indices corresponding to inverse propagators in the numerator.
For unit propagator powers ($j_1=\ldots=j_n=1$), we also write
$\Delta_k(v_1,\ldots,v_n):=
\prod_{i=1}^n\Delta_k(v_i)$. In particular, the angular integral without denominators takes the simple form
\eq
    I_0(\varepsilon)
    =\int\mathrm{d}\Omega_k
    =\frac{\Omega_{D-2}}{\Omega_{D-4}}
    =\frac{2\pi}{D-3}
    =\frac{2\pi}{1-2\varepsilon}\,.
    \label{eq:I0_master}
\en

Throughout this work we assume that the normalized external vectors
$v_1,\ldots,v_n$ are linearly independent in $\mathbb{R}^{1,D-1}$.
Otherwise, a linear dependence $\sum\limits_{i=1}^n \alpha_i v_i = 0$ would
imply $\sum_{i=1}^n \alpha_i \Delta_k^{-1}(v_i) = 0$, meaning that
one inverse propagator is a linear combination of the others,
and elementary partial fractioning immediately reduces the $n$-denominator
integral to $(n-1)$-denominator integrals with shifted propagator indices.
Even when the four-vectors $v_1,\ldots,v_n$ are linearly independent
in Minkowski space, their spatial parts
$\boldsymbol{v}_1,\ldots,\boldsymbol{v}_n$ may still satisfy
a linear dependence of the form
\eq 
  \sum\limits_{i=1}^{n} \lambda_i \, \boldsymbol{v}_i =
  \boldsymbol{0} \,, \qquad \text{with} \qquad \Lambda
  := \sum\limits_{i=1}^{n} \lambda_i \neq 0 \,.
\label{eq:spatial_dependence_def}
\en
Note that $\Lambda \neq 0$ is guaranteed by the linear independence
of the four-vectors $v_i = (1, \boldsymbol{v}_i)$,
since $\sum\limits_{i=1}^n \lambda_i v_i = (\Lambda, \boldsymbol{0})
= \Lambda e_0 \neq 0$.
In Ref.~\cite{Lyubovitskij:2021ges},
it was shown that Eq.~\eqref{eq:spatial_dependence_def} leads directly
to a rotationally invariant partial-fractioning identity (the LWZ lemma):
\eq\label{eq:LWZ_lemma_general}
  \Delta_k(v_1,\ldots,v_n) = \sum\limits_{i=1}^{n}
  \frac{\lambda_i}{\Lambda} \,
  \Delta_k(v_1,\ldots,\widehat{v_i},\ldots,v_n)
  \,,
\en
where the hat indicates the omission of the corresponding argument.
In Ref.~\cite{Lyubovitskij:2021ges}, Eq.~\eqref{eq:LWZ_lemma_general}
was used to reduce two-denominator integrals with collinear spatial
vectors ($n=2$) and three-denominator integrals with coplanar spatial
vectors ($n=3$) by solving for the weights $\lambda_i$ case by case.
However, when the spatial vectors $\boldsymbol{v}_1,\ldots,\boldsymbol{v}_n$
are linearly independent (such as $n=2$ non-collinear momenta or $n=3$
non-coplanar momenta), no nontrivial solution to
Eq.~\eqref{eq:spatial_dependence_def} exists, and
Eq.~\eqref{eq:LWZ_lemma_general} cannot be applied at fixed dimension $D$.
In Secs.~\ref{sec:gram_relations}-\ref{sec:reduction_relations}
and Appendix~\ref{app:lwz}, we show that our
Gram-matrix formalism both reproduces Eq.~\eqref{eq:LWZ_lemma_general}
whenever Eq.~\eqref{eq:spatial_dependence_def} holds---giving the
normalized weights $\lambda_i/\Lambda$ in closed form via Gram-matrix
cofactors---and provides exact dimensional-shift recurrences when the
spatial momenta are linearly independent.

\subsection{Angular integrals with up to four denominators}
\label{sec:general4}

We first consider kinematics with at most four fixed
external momenta, $N\leq4$, so that $n\leq N\leq4$.

In dimensional regularization, it is convenient to decompose the
$D$-dimensional Minkowski space into physical and evanescent subspaces:
\eq 
\mathbb{R}^{1,D-1} = \mathbb{R}_{\rm phys} \oplus \mathbb{R}_{\rm ev}\,,
\en
where
\eq 
  \mathbb{R}_{\rm phys} = \mathbb{R}^{1,\,3} = \mathbb{R} \oplus
  \mathbb{R}^3 = \mathrm{span}(e_0,\ldots,e_3) \,,
  \quad
  \mathbb{R}_{\rm ev} = \mathbb{R}^{D-4}
  = \mathrm{span}(e_4,\ldots,e_{D-1})  \,.
\en
Accordingly, any $D$-vector $a^\mu$ splits as
\eq 
a^\mu = a_{\rm phys}^\mu + a_{\rm ev}^\mu \,, \qquad \mu = 0,\ldots,D-1 \,,
\en
with components and inner product given by
\eq 
\begin{aligned}
  a_{\rm phys}^\mu &= (a^0,a^1,a^2,a^3,0,\ldots,0) =
  (a^0,\boldsymbol{a},\hat{0}) \,,\\
a_{\rm ev}^\mu &= (0_4,a^4,\ldots,a^{D-1}) = (0_4,\hat{a})\,, \\
a \cdot b &= a_{\rm phys} \cdot b_{\rm phys}
+ a_{\rm ev} \cdot b_{\rm ev} = a^0 b^0
- \boldsymbol{a} \cdot \boldsymbol{b} - \hat{a} \cdot \hat{b} \,.
\end{aligned}
\en
In particular, the $(D-1)$-dimensional spatial part of
the integration momentum decomposes as
$\vec{k}=(\boldsymbol{k},\hat{k})$.

In the rest frame of $P$, Eq.~\eqref{eq:P_definition}
implies a linear dependence among the spatial parts of
the fixed external momenta,
\eq
    \vec p_1+\vec p_2-\sum_{i=3}^{N}\vec p_i
    =\vec 0\,.
    \label{eq:spatial_momentum_conservation}
\en
Since there are at most four of them, no more than three
spatial directions can be linearly independent. Together with the rotational
invariance of the integration measure, this allows us to orient
our coordinate system such that all external momenta lie entirely
within the four-dimensional physical subspace
$\mathbb{R}_{\rm phys}$\footnote{For processes with $N > 4$ external
momenta, the spatial parts may span more than three directions,
requiring additional resolved angles. We treat the general case
of arbitrary $N$ in Sec.~\ref{sec:general_N}.}. Consequently,
their evanescent components vanish\footnote{The need for this rotation depends on the regularization
scheme. In conventional dimensional regularization
(CDR)~\cite{Ellis:2011cr}, all momenta are treated as
$D$-dimensional, and four is the maximal number of fixed external
momenta that can always be rotated into $\mathbb R_{\rm phys}$
in the rest frame of $P$. In schemes where the momenta of resolved
external states are kept four-dimensional, such as the
't~Hooft--Veltman (HV) scheme~\cite{tHooft:1972tcz} and the
four-dimensional helicity (FDH) scheme~\cite{Bern:2002zk},
the condition $v_{i;\,{\rm ev}}=0$ already holds by construction,
and no such rotation is required.
In all schemes, the angular integration over $k$ remains $D$-dimensional.}:
\eq 
  v_{i} = v_{i; \,{\rm phys}} \quad \text{and} \quad v_{i; \,{\rm ev}} = 0
  \,, \qquad i = 1,\dots,n \,.
\en
As a result, the Minkowski scalar products of the $D$-dimensional
external vectors are entirely determined by their spatial parts:
\eq 
\label{eq:scalar_product_d}
v_{ij} := v_i \cdot v_j = 1 - \boldsymbol{v}_{ij} \,,
\en
where the Euclidean scalar products of the spatial
vectors $\boldsymbol{v}_i \in \mathbb{R}^3$ are denoted by
\eq 
\label{eq:scalar_product_d-1}
\boldsymbol{v}_{ij} := \boldsymbol{v}_i \cdot \boldsymbol{v}_j \,.
\en
The number of spatial directions actually resolved by the propagators is
\eq
    a:=\dim\mathrm{span}(\boldsymbol v_1,\ldots,\boldsymbol v_n)
    =\mathrm{rank}(\boldsymbol v_{ij})_{i,j=1}^n\,,
    \qquad a\leq\min(n,3)\,.
    \label{eq:a_def}
\en
By assumption, the external vectors $v_1,\ldots,v_n$ are linearly
independent and therefore span an $n$-dimensional subspace of
$\mathbb R^{1,3}$. Their spatial parts, however, need not be
linearly independent. Since the projection onto $\mathbb R^3$
removes only the time component, it can lower the rank by at most
one. Consequently, only two cases are possible,
\begin{equation}
    a=n
    \qquad\text{or}\qquad
    a=n-1\,,
    \label{eq:a_two_cases}
\end{equation}
corresponding to linearly independent and linearly dependent
spatial parts, respectively. In particular, for $n=4$ only the second case is possible,
since $a\leq3$.

\begin{figure}[htbp]
    \centering
    \includegraphics[width=0.55\textwidth]{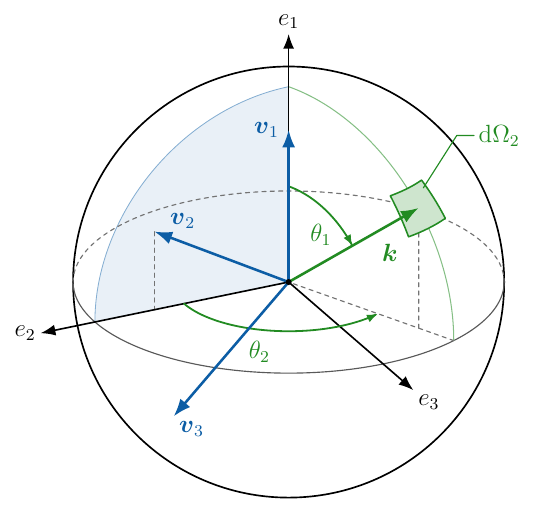}
    \caption{Illustration of the choice of spatial axes and the
    angular parameterization of $\boldsymbol k$ in the rest frame
    of $P$ for $D=4$ and $a=3$. The shaded blue region lies in
    the plane spanned by $\boldsymbol v_1$ and $\boldsymbol v_2$,
    while $\boldsymbol v_3$ has a non-vanishing component along
    $e_3$. The green surface element represents the solid angle
    element $\mathrm d\Omega_2
    =\sin\theta_1\,\mathrm d\theta_1\,\mathrm d\theta_2$.}
    \label{fig:angular_coordinates}
\end{figure}

It is convenient to orient the spatial axes such that
\eq
    \boldsymbol v_i\in
    \mathrm{span}(e_1,\ldots,e_{\min(i,a)})\,,
    \qquad i=1,\ldots,n\,,
    \label{eq:axes_general}
\en
so that the resolved directions are the first $a$ axes.
In particular, for $a=3$, this gives
\eq
    \boldsymbol v_1\in\mathrm{span}(e_1)\,,\qquad
    \boldsymbol v_2\in\mathrm{span}(e_1,e_2)\,,\qquad
    \boldsymbol v_{3,4}\in\mathrm{span}(e_1,e_2,e_3)\,.
    \label{eq:axes}
\en
For geometrical intuition, the choice of spatial axes and the
angular parameterization of $\boldsymbol k$ in the four-dimensional
limit are illustrated in Fig.~\ref{fig:angular_coordinates}.

We then parameterize the $D$-vector $k$ in spherical
coordinates as
\eq 
  k = (1, \boldsymbol{k},\hat{k})
  = \left(1,  \,\cos\theta_1 \,,\sin\theta_1\cos\theta_2 \,,
\sin\theta_1\sin\theta_2\cos\theta_3 \,,
\sin\theta_1\sin\theta_2\sin\theta_3  \, \hat{\boldsymbol{n}}\right) \,,
\label{eq:k_param}
\en
where $\hat{\boldsymbol{n}}$ is an arbitrary unit vector
in $\mathbb{R}_{\rm ev}$. Since $v_{i;\,{\rm ev}}=0$, the scalar products $v_i\cdot k$
are independent of $\hat{\boldsymbol n}$. With the choice of
axes~\eqref{eq:axes_general}, each inverse propagator
$\Delta_k^{-1}(v_i)$ depends on at most the first $\min(i,a)$
angles. Consequently, the full propagator product depends only
on $\theta_1,\ldots,\theta_a$. Integrating over the
unresolved physical angles $\theta_{a+1},\dots,\theta_3$ and
the evanescent sphere yields the area $\Omega_{D-2-a}$ of
the $(D-2-a)$-dimensional unit sphere. The measure therefore reduces to
\eq
  \mathrm{d}\Omega_{k} = \frac{\Omega_{D-2-a}}{\Omega_{D-4}}
  \prod_{i=1}^{a}\mathrm{d}\theta_i  \,
\sin^{D-2-i}\theta_i \,,
\qquad \theta_i \in [0,\pi] \,.
\label{eq:measure}
\en

The choice of axes~\eqref{eq:axes_general} induces an orthogonal decomposition
of the physical spatial space $\mathbb{R}^3$ into the resolved subspace
\eq 
\label{eq:par_3_space}
\mathbb{R}_{\rm res}^{(a)} \equiv
\mathrm{span}(\boldsymbol{v}_1,\dots,\boldsymbol{v}_n)
= \mathrm{span}(e_1,\dots,e_a) \,,
\qquad \dim\mathbb{R}_{\rm res}^{(a)} = a \,,
\en
and the unresolved physical subspace
\eq\label{eq:perp_3_space}
\mathbb{R}_{\rm unres}^{(a)} &=& \big(\mathbb{R}_{\rm res}^{(a)}\big)^{\perp}
\cap \mathbb{R}^3 =
\begin{cases}
\mathrm{span}(e_{a+1},\dots,e_{3}) \,, & \text{for } a < 3\,, \\[1ex]
\{0\}\,, & \text{for } a = 3 \,,
\end{cases}
\nonumber\\
\dim\mathbb{R}_{\rm unres}^{(a)} &=& 3 - a \,.
\en
Consequently, $\mathbb{R}_{\rm phys}$ decomposes as
\eq 
  \mathbb{R}_{\rm phys} = \mathbb{R}
  \oplus \mathbb{R}_{\rm res}^{(a)} \oplus \mathbb{R}_{\rm unres}^{(a)} \,.
\en
Adjoining the evanescent directions defines the full perpendicular subspace
\eq 
  \mathbb{R}_\perp^{(a)} = \mathbb{R}_{\rm unres}^{(a)}
  \oplus \mathbb{R}_{\rm ev} \,,
\qquad \dim\mathbb{R}_\perp^{(a)} = D - 1 - a \,.
\en
To isolate the components of $k$ that do not enter the propagators
in Eq.~\eqref{eq:master}, we define the squared Euclidean lengths
of its unresolved physical and evanescent components:
\eq 
\rho_{\rm unres}^{(a)} = \sum_{r=a+1}^{3} k_r^2\,,
\qquad
\rho_{\rm ev} = \hat{k}^2 = \sin^2\theta_1\sin^2\theta_2\sin^2\theta_3\,.
\en
Their sum gives the squared Euclidean length of the projection
of the spatial part of $k$ onto $\mathbb R_\perp^{(a)}$,
\eq
    \rho_\perp^{(a)}
    =\rho_{\rm unres}^{(a)}+\rho_{\rm ev}\,.
\en
Since $k$ is massless ($k^2 = 0$) and normalized to $k^0 = 1$,
the on-shell condition reads
\eq 
\label{eq:k_massless_constraint}
0 = k^2 = k_{\rm phys}^2 - \hat{k}^2
= 1 - \sum_{r=1}^{a} k_r^2 - \rho_\perp^{(a)}\,.
\en
Thus $\rho_\perp^{(a)}$ is expressed entirely in terms
of the resolved components of $k$:
\eq 
\label{eq:rho_perp_rank}
\rho_\perp^{(a)} = 1 - \sum_{r=1}^{a} k_r^2 = \prod_{i=1}^{a} \sin^2\theta_i
 \,,
\en
where the last equality follows directly from Eq.~\eqref{eq:k_param}.
Inserting $\rho_\perp^{(a)}$ into the angular integral raises
the power of each $\sin\theta_i$ ($1\leq i\leq a$) by two
in Eq.~\eqref{eq:measure}, which is equivalent to shifting
the spacetime dimension $D\to D+2$ 
($\varepsilon\to\varepsilon-1$), up to a ratio of solid angles.
Using Eq.~\eqref{eq:n_sphere_area}, we obtain
\eq
\begin{aligned}
    &\int\mathrm d\Omega_k\,\rho_\perp^{(a)}
       \prod_{i=1}^n\Delta_k(v_i)^{j_i}\\
    &\quad=
    \frac{\Omega_{D-2-a}}{\Omega_{D-4}}
    \int\prod_{i=1}^{a}
       \mathrm d\theta_i\,\sin^{D-i}\theta_i
       \prod_{i=1}^n\Delta_k(v_i)^{j_i}\\
    &\quad=
    \frac{D-1-a}{D-3}\,
    I_{j_1,\ldots,j_n}^{(m)}
       (v_1,\ldots,v_n,\varepsilon-1)\,.
\end{aligned}
\label{eq:d_shift_rank}
\en
It is worth noting that the dimensional-shift prefactor depends
only on the spatial rank $a$ and the spacetime dimension $D$.
In particular, it is independent of the number of denominators,
their powers and the masses of the external vectors.

\section{Basis completion by auxiliary vectors}
\label{sec:auxiliary_vectors_procedure}

When $n=4$, the linearly independent external four-vectors
$v_1,\ldots,v_4$ form a basis of $\mathbb R^{1,3}$ in which
the resolved physical part of $k$ can be expanded.
To employ the same four-dimensional expansion in sectors with
$n<4$ denominators, we complete the set $\{v_1,\ldots,v_n\}$
to a basis of $\mathbb R^{1,3}$ by adjoining $4-n$ auxiliary
vectors $v_{n+1}^{\rm aux},\ldots,v_4^{\rm aux}$.
We impose the following requirements on the auxiliary vectors:
\begin{itemize}
    \item Together with $v_1,\ldots,v_n$, they must form
    a basis of $\mathbb R^{1,3}$.
    \item They must obey the same normalization as the external
    vectors, $(v_j^{\rm aux})^0=1$.
    \item Their evanescent components must vanish,
    $v_{j;\,{\rm ev}}^{\rm aux}=0$.
    \item Their spatial parts must lie in the unresolved subspace
    $\mathbb R_{\rm unres}^{(a)}$, with the purely temporal vector
    $e_0=(1,\boldsymbol 0)$ included whenever possible.
\end{itemize}
Our choice of auxiliary vectors is guided by the structure of
$\mathbb R_{\rm unres}^{(a)}$ and defined in
Eq.~\eqref{eq:perp_3_space}. As established in Eq.~\eqref{eq:a_two_cases}, only the two cases
$a = n - 1$ and $a = n$ occur. In the coordinate system~\eqref{eq:axes_general},
let $\Pi^{(a)}_{\rm unres}$ denote the orthogonal projector onto
$\mathbb{R}^{(a)}_{\rm unres}$, acting on the spatial unit basis vectors
$\boldsymbol{e}_r$ as
\eq 
\Pi_{\rm unres}^{(a)}\boldsymbol{e}_r =
\begin{cases}
\boldsymbol{0}  \,, & 1 \le r \le a \,, \\
\boldsymbol{e}_r\,, & a < r \le 3\,.
\end{cases}
\en
The basis completion for any $n < 4$ is then given by the unified prescription
\eq 
\boxed{\;
v^{\rm aux}_j = (1,\boldsymbol{e}_j) \quad \text{for } j = n+1 \,\dots,3\,,
\qquad
v^{\rm aux}_4 =
\big(1,\Pi^{(a)}_{\rm unres}\boldsymbol{e}_n\big)\,.
}
\label{eq:aux_completion_rule}
\en
The vectors $v^{\rm aux}_{n+1},\dots,v^{\rm aux}_3$ are identical
in both cases of Eq.~\eqref{eq:a_two_cases}, whereas the distinction
between $a = n - 1$ and $a = n$ resides entirely in $v^{\rm aux}_4$:
for $a = n - 1$ the direction $\boldsymbol{e}n$ is unresolved and
$\Pi^{(a)}_{\rm unres}\boldsymbol{e}_n = \boldsymbol{e}_n$,
while for $a = n$ the direction $\boldsymbol{e}_n$ is resolved
and $\Pi^{(a)}_{\rm unres} \boldsymbol{e}_n = \boldsymbol{0}$,
yielding $v^{\rm aux}_4 = (1,\boldsymbol{0}) = e_0$.
In the former case $e_0$ already lies in $\mathrm{span}(v_1,\ldots,v_n)$,
whereas in the latter case $e_0$ is supplied directly by $v^{\rm aux}_4$.
In both cases the completed set 
$\{v_1,\ldots,v_n,v^{\rm aux}_{n+1},\ldots,v^{\rm aux}_4\}$
forms a basis of $\mathbb{R}^{1,3}$, as summarized
in Table~\ref{tab:aux_vectors}.
\begin{table}[htbp]
\centering
\begin{tabular}{c|c|c|c|c|c}
\hline 
\multirow{2}{*}{$n$}
& \multirow{2}{*}{$a$}
& \multirow{2}{*}{$\mathbb{R}_{\rm unres}^{(a)}$}
& \multicolumn{3}{c}{Auxiliary vectors} \\
\cline{4-6}
& & & $v^{\rm aux}_2$ & $v^{\rm aux}_3$ & $v^{\rm aux}_4$ \\
\hline
4 & 3 & $\{0\}$ & --- & --- & --- \\
\hline
\multirow{2}{*}{3}
& 3 & $\{0\}$
& \multirow{2}{*}{---}
& \multirow{2}{*}{---}
& $(1,\boldsymbol{0})$ \\
\cline{2-3}\cline{6-6}
& 2 & $\operatorname{span}(\boldsymbol{e}_3)$
& & & $(1,\boldsymbol{e}_3)$ \\
\hline
\multirow{2}{*}{2}
& 2 & $\operatorname{span}(\boldsymbol{e}_3)$
& \multirow{2}{*}{---}
& \multirow{2}{*}{$(1,\boldsymbol{e}_3)$}
& $(1,\boldsymbol{0})$ \\
\cline{2-3}\cline{6-6}
& 1 & $\operatorname{span}(\boldsymbol{e}_2,\boldsymbol{e}_3)$
& & & $(1,\boldsymbol{e}_2)$ \\
\hline
\multirow{2}{*}{1}
& 1 & $\operatorname{span}(\boldsymbol{e}_2,\boldsymbol{e}_3)$
& \multirow{2}{*}{$(1,\boldsymbol{e}_2)$}
& \multirow{2}{*}{$(1,\boldsymbol{e}_3)$}
& $(1,\boldsymbol{0})$ \\
\cline{2-3}\cline{6-6}
& 0 & $\mathbb{R}^3$
& & & $(1,\boldsymbol{e}_1)$ \\
\hline
\end{tabular}
\caption{Auxiliary vectors completing the basis of $\mathbb{R}^{1,3}$
  for the two spatial-rank cases $a = n$ and $a = n-1$.}
\label{tab:aux_vectors}
\end{table}
\noindent
For $n<4$, the dependence of the auxiliary vectors on the
spatial rank $a$ can be expressed explicitly.
Since $n-a\in\{0,1\}$, we have
$\Pi_{\rm unres}^{(a)}\boldsymbol e_n=(n-a)\boldsymbol e_n$,
so that
\begin{equation}
\label{eq:v44_na}
\begin{aligned}
    v_4^{\rm aux}&=\big(1,(n-a)\boldsymbol e_n\big)\,,\\
    v_{44}&=(v_4^{\rm aux})^2
    =1-(n-a)^2=1+a-n
    =
    \begin{cases}
        1\,, & a=n\,,\\
        0\,, & a=n-1\,.
    \end{cases}
\end{aligned}
\end{equation}
All scalar products involving auxiliary vectors are fixed
constants. Among these, $v_{44}$ is the only one that explicitly
depends on the spatial rank $a$ at fixed $n$.

\section{Gram-matrix relations for propagators}

\label{sec:gram_relations}
Let $G$ be the $4 \times 4$ Gram matrix~\cite{Gram:1883,Byckling:1973}
of the completed basis ${v_1,\ldots,v_4}$ of $\mathbb{R}^{1,3}$:
\eq 
\label{eq:gram_matrix}
G =
\begin{pmatrix}
v_{11} & v_{12} & v_{13} & v_{14} \\
v_{21} & v_{22} & v_{23} & v_{24} \\
v_{31} & v_{32} & v_{33} & v_{34} \\
v_{41} & v_{42} & v_{43} & v_{44}
\end{pmatrix}\,.
\en
Because ${v_1,\ldots,v_4}$ spans the non-degenerate Minkowski space
$\mathbb{R}^{1,3}$, we have $\det G \neq 0$. For $n < 4$, the Gram matrix
naturally exhibits a $2 \times 2$ block structure separating the $n$
normalized external momenta from the $4-n$ auxiliary vectors:
\eq 
G =
\begin{pmatrix}
G_{\rm ext} & J_{n \times (4-n)} \\
J_{(4-n) \times n} & G_{\rm aux}
\end{pmatrix}\,,
\label{eq:gram_block_structure}
\en
where $(G_{\rm ext})_{ij} = v_{ij}$ for $1 \le i,j \le n$, all entries
of the rectangular coupling blocks $J_{n \times (4-n)}$ equal $1$
(since the auxiliary spatial vectors are orthogonal to
$\mathbb{R}_{\rm res}^{(a)}$), and the $(4-n)\times(4-n)$
auxiliary block is
\eq 
G_{\rm aux} =
\begin{pmatrix}
0 & \cdots & 1 & 1 \\
\vdots & \ddots & \vdots & \vdots \\
1 & \cdots & 0 & 1 \\
1 & \cdots & 1 & a - n + 1 
\end{pmatrix}\,.
\label{eq:G_aux_block}
\en
In particular, the last row of $G$ for $n < 4$ is $(1,1,1,a-n+1)$
by Eq.~\eqref{eq:v44_na}.
The propagators resolve only the first $a$ spatial components of $k$.
We therefore consider the projection of $k$ onto
$\mathbb{R} \oplus \mathbb{R}_{\rm res}^{(a)}$:
\eq 
k_{\rm res} = (1,\boldsymbol{k}_{\rm res}^{(a)},\hat{0})\,,
\qquad
\boldsymbol{k}_{\rm res}^{(a)} = \sum_{r=1}^a k_r \boldsymbol{e}_r
\,.
\label{eq:k_res}
\en
For each external vector $v_i$ ($1\leq i\leq n$),
$\boldsymbol v_i$ lies in $\mathbb R_{\rm res}^{(a)}$,
so that the projection $k\to k_{\rm res}$ leaves
$v_i\cdot k$ unchanged. For each auxiliary vector
($n<i\leq4$), the spatial part lies in
$\mathbb R_{\rm unres}^{(a)}$, so that only its unit time
component contributes to $v_i\cdot k_{\rm res}$.
We therefore introduce the column vector of scalar products
\begin{equation}
\begin{aligned}
    \Delta_i&:=v_i\cdot k_{\rm res}=
    \begin{cases}
        \Delta_k^{-1}(v_i)=v_i\cdot k\,,
            &1\leq i\leq n\,,\\
        1\,,&n<i\leq4\,,
    \end{cases}\\[3pt]
    \Delta&=\bigl(
        \Delta_k^{-1}(v_1),\ldots,\Delta_k^{-1}(v_n),
        \underbrace{1,\ldots,1}_{4-n}
    \bigr)^{\rm T}\,.
\end{aligned}
\label{eq:D_row}
\end{equation}
Note that for $n < 4$, the full inverse propagator of the auxiliary vector $v_4^{\rm aux}$ is $\Delta_k^{-1}(v_4^{\rm aux}) = 1 - (n-a)k_n$, whereas its projected
scalar product in Eq.~\eqref{eq:D_row} is
$\Delta_4 = v_4^{\rm aux} \cdot k{\rm res} = 1$
for both $a = n$ and $a = n-1$.
Expanding $k_{\rm res}^\mu$ in the basis ${v_1,\ldots,v_4}$,
\eq 
k^\mu_{\rm res} = \sum_{i=1}^4 \alpha_i v_i^\mu\,,
\en
and contracting with $v_j^\mu$ yields
$\Delta_j = \sum_{i=1}^4 G_{ji}\alpha_i$, or $\Delta = G\alpha$.
Since $\det G \neq 0$, the expansion coefficients are uniquely
given by $\alpha = G^{-1}\Delta$, so that
\eq
\label{eq:k_res_through_v}
k^\mu_{\rm res} = \sum_{i=1}^4 (G^{-1}\Delta)_i v_i^\mu\,.
\en
We now apply the two kinematic constraints on $v_i$ and $k$---namely,
the temporal normalization $v_i^0 = k^0 = 1$ and the massless on-shell
condition $k^2 = 0$---to Eq.~\eqref{eq:k_res_through_v}.
First, taking the $\mu = 0$ component of Eq.~\eqref{eq:k_res_through_v}
gives
\eq 
\label{eq:k0_res_through_v0}
1 = k^0 = k^0_{\rm res} = \sum_{i=1}^4 (G^{-1}\Delta)_i v_i^0
= \sum\limits_{i=1}^4 (G^{-1}\Delta)_i\,.
\en
Introducing the four-component column vector
of ones $\mathbf{1} = (1,1,1,1)^{\rm T}$,
we obtain the \emph{\textbf{\emph{linear relation}}}:
\eq 
\label{eq:linear_relation}
\boxed{
\mathbf{1}^{\rm T} G^{-1} \Delta = 1}\,.
\en
Second, substituting Eq.~\eqref{eq:k_res_through_v}
into the on-shell relation
$k_{\rm res}^2 = 1 - \sum\limits_{r=1}^a k_r^2 = \rho_\perp^{(a)}$
from Eq.~\eqref{eq:rho_perp_rank} yields
\eq 
\rho^{(a)}_{\perp} = k_{{\rm res},\mu} \, k_{\rm res}^\mu
= \sum\limits_{i,j=1}^4 (G^{-1}\Delta)_i \, G_{ij} \, (G^{-1}\Delta)_j
= \sum\limits_{i,j=1}^4 (G^{-1})_{ij} \Delta_i \, \Delta_j\,,
\en
which in matrix form reads as the \emph{\textbf{\emph{quadratic relation}}}:
\eq 
\label{eq:quadratic_relation}
\boxed{
\Delta^{\rm T} G^{-1} \Delta = \rho^{(a)}_{\perp}}\,.
\en
Equation~\eqref{eq:linear_relation} is linear in the inverse
propagators and leads to reduction relations at fixed
spacetime dimension $D$. Equation~\eqref{eq:quadratic_relation}
is quadratic in the inverse propagators and, upon angular
integration, relates integrals in $D$ and $D+2$ dimensions
through the insertion of $\rho_\perp^{(a)}$, according to
Eq.~\eqref{eq:d_shift_rank}.

To write both relations explicitly in terms of Gram-matrix cofactors,
we define
\eq 
\label{eq:master_c}
C^{(n,a)}_{ij} = (-1)^{i+j}\det G^{(i|j)}\,,
\en
where $G^{(i|j)}$ is the $3\times 3$ submatrix obtained by deleting
row $i$ and column $j$ of $G$. Since $G$ is symmetric,
$C^{(n,a)}_{ij} = C^{(n,a)}_{ji}$ and
\eq 
\label{eq:G_through_C}
(G^{-1})_{ij} = \frac{C^{(n,a)}_{ij}}{\det G}\,,
\qquad
\det G = \sum\limits_{j=1}^4 v_{ij} \, C^{(n,a)}_{ij} \quad (\text{for any fixed } i)
\,.
\en
Substituting Eqs.~\eqref{eq:D_row} and~\eqref{eq:G_through_C}
into Eq.~\eqref{eq:linear_relation} and separating the
contributions from external ($1\leq i\leq n$) and auxiliary
($n<r\leq4$) vectors gives
\eq 
\label{eq:rn_resolved_linear}
\det G
= \sum\limits_{i=1}^n \left(\sum_{j=1}^4 C^{(n,a)}_{ij}\right)
\Delta_k^{-1}(v_i)
+ \sum\limits_{r=n+1}^4 \sum\limits_{j=1}^4 C^{(n,a)}_{rj}\,.
\en
Similarly, Eq.~\eqref{eq:quadratic_relation} becomes
\eq 
\label{eq:rn_resolved_quad}
\begin{aligned}
(\det G) \, \rho_\perp^{(a)}
&= \sum_{i,j=1}^n
C^{(n,a)}_{ij} \, \Delta_k^{-1}(v_i) \, \Delta_k^{-1}(v_j) \\
&+ 2\sum_{i=1}^n \sum_{r=n+1}^4
C^{(n,a)}_{ir} \, \Delta_k^{-1}(v_i)
+ \sum\limits_{r,t=n+1}^4 C^{(n,a)}_{rt}\,.
\end{aligned}
\en
Multiplying Eqs.~\eqref{eq:rn_resolved_linear}
and~\eqref{eq:rn_resolved_quad} by
$\Delta_k(v_1,\ldots,v_n) = \prod\limits_{i=1}^n \Delta_k(v_i)$
converts inverse propagators into propagator cancellations.
For the \textbf{\emph{linear relation}}, collecting terms proportional to
$\Delta_k(v_1,\ldots,v_n)$ yields
\eq
\label{eq:rn_resolved_linear_den}
& &\left(\det G - \sum\limits_{r=n+1}^4 \sum\limits_{j=1}^4 C^{(n,a)}_{rj}\right)
\Delta_k(v_1,\ldots,v_n) \nonumber\\
&=& \sum\limits_{i=1}^n \left(\sum\limits_{j=1}^4 C^{(n,a)}_{ij}\right)
\Delta_k(v_1,\ldots,\widehat{v_i},\ldots,v_n) \,.
\en
For the \textbf{\emph{quadratic relation}}, off-diagonal physical terms cancel
two propagators, while diagonal terms leave a single inverse
propagator $\Delta_k^{-1}(v_i)$ in the numerator:
\eq 
\label{eq:rn_resolved_quad_den}
\begin{aligned}
&(\det G)\,\rho_\perp^{(a)}\,\Delta_k(v_1,\ldots,v_n) \\
&=\sum\limits_{i=1}^n
\left(C^{(n,a)}_{ii}\Delta_k^{-1}(v_i)
+ 2\sum\limits_{r=n+1}^4 C^{(n,a)}_{ir}\right)
\Delta_k(v_1,\ldots,\widehat{v_i},\ldots,v_n) \\
&+ 2\sum\limits_{i=1}^{n-1} \sum\limits_{j=i+1}^n C^{(n,a)}_{ij},
\Delta_k(v_1,\ldots,\widehat{v_i}\,\ldots\,
\widehat{v_j},\ldots,v_n)\\
&+ \left(\sum\limits_{r,t=n+1}^4 C^{(n,a)}_{rt}\right)
\Delta_k(v_1,\ldots,v_n) \,.
\end{aligned}
\en
For $n = 4$, all sums over auxiliary indices are empty.
Explicit expressions for the cofactors $C^{(n,a)}_{ij}$
in all sectors are collected in Appendix~\ref{app:gram_cofactors}.

\section{Numerator reduction by reflection symmetry}
\label{sec:reflection_numerators}

While the \textbf{\emph{linear relation}}~\eqref{eq:rn_resolved_linear_den}
involves only unit-power scalar propagators, the quadratic
relation~\eqref{eq:rn_resolved_quad_den} contains single
inverse propagators $\Delta_k^{-1}(v_i)$ in its diagonal terms.
These numerators can be eliminated algebraically using orthogonal
projection and reflection symmetry.
Integrating each diagonal numerator term over the angular
measure~\eqref{eq:measure} yields an integral of the form
\eq
I_{1,\ldots,-1,\ldots,1}^{(m)}(v_1,\ldots,v_n,\varepsilon)
= \int \mathrm{d}\Omega_k\,\Delta_k^{-1}(v_i)\,
\Delta_k(v_1,\ldots,\widehat{v_i},\ldots,v_n)\,,
\label{eq:rn_single_numerator}
\en
where the index $-1$ sits in the $i$-th position ($1 \le i \le n$).
Once $\Delta_k(v_i)$ has cancelled, the remaining $n-1$
denominators resolve only the spatial directions spanned by
$\boldsymbol v_1,\ldots,\widehat{\boldsymbol v_i},\ldots,
\boldsymbol v_n$. In analogy with Eq.~\eqref{eq:a_def},
we denote the corresponding spatial rank by
\begin{equation}
    a_{\,\widehat i}:=
    \dim\mathrm{span}
    (\boldsymbol v_1,\ldots,\widehat{\boldsymbol v_i},
    \ldots,\boldsymbol v_n)\,.
    \label{eq:rn_surviving_rank}
\end{equation}
Since removing one vector can lower the spatial rank by
at most one, the two possibilities are
$a_{\,\widehat i}=a$ and $a_{\,\widehat i}=a-1$. 
Expanding the orthogonal projection of $\boldsymbol{v}_i$
onto this subspace as
\eq
\operatorname{proj}_{\operatorname{span}
(\boldsymbol{v}_1,\ldots,\widehat{\boldsymbol{v}_i},\ldots,\boldsymbol{v}_n)}
\boldsymbol{v}_i
= \sum\limits_{\substack{j=1\,j\ne i}}^n
\beta^{(n,a)}_{ij}\boldsymbol{v}_j \,,
\label{eq:rn_spaces}
\en
we decompose $\boldsymbol{v}_i$ into parallel and perpendicular parts:
\eq
\boldsymbol{v}_i = \sum\limits_{\substack{j=1\,j\ne i}}^n
\beta^{(n,a)}_{ij}\boldsymbol{v}_j + \boldsymbol{v}_{i,\perp}\,,
\qquad
\boldsymbol{v}_{i,\perp} \cdot \boldsymbol{v}_\ell = 0
\quad (1 \le \ell \le n\, \ \ell \ne i)\,.
\label{eq:rn_projection}
\en
Explicit formulas for $\beta^{(n,a)}_{ij}$ in terms of
Gram-matrix cofactors are derived
in Appendix~\ref{app:projection_coefficients}.
Substituting $\boldsymbol{v}_j \cdot \boldsymbol{k} = 1 - \Delta_k^{-1}(v_j)$
into $\Delta_k^{-1}(v_i) = 1 - \boldsymbol{v}_i \cdot \boldsymbol{k}$ gives
\eq
\Delta_k^{-1}(v_i) =
1 + \sum\limits_{\substack{j=1\,j\ne i}}^n
\beta^{(n,a)}_{ij}\bigl(\Delta_k^{-1}(v_j) - 1\bigr)
- \boldsymbol{v}_{i,\perp} \cdot \boldsymbol{k}\,.
\label{eq:rn_affine}
\en
Multiplying Eq.~\eqref{eq:rn_affine} by
$\Delta_k(v_1,\ldots,\widehat{v_i},\ldots,v_n)$ cancels $\Delta_k(v_j)$
in each term proportional to $\Delta_k^{-1}(v_j)$:
\eq
\begin{aligned}
&\Delta_k^{-1}(v_i)\Delta_k(v_1,\ldots,\widehat{v_i}\,,\ldots,v_n)\\
&\quad = \left(1 - \sum\limits_{\substack{j=1,\,j\ne i}}^n\beta^{(n,a)}_{ij}\right)
\Delta_k(v_1,\ldots,\widehat{v_i}\,,\ldots,v_n)\\
&\qquad + \sum\limits_{\substack{j=1,\,j\ne i}}^n\beta^{(n,a)}_{ij}
\Delta_k(v_1,\ldots,\widehat{v_i},\ldots,\widehat{v_j}\,,\ldots,v_n)\\
&\qquad - (\boldsymbol{v}_{i,\perp} \cdot \boldsymbol{k})
\, \Delta_k(v_1,\ldots,\widehat{v_i}\,,\ldots\,v_n)\,.
\end{aligned}
\label{eq:rn_product}
\en
If $a_{\,\widehat{i}} = a$, then $\boldsymbol{v}_i$ lies in the span
of the remaining spatial vectors, so
$\boldsymbol{v}_{i,\perp} = \boldsymbol{0}$ identically.
If $a_{\,\widehat{i}} = a - 1$, then
$\boldsymbol{v}_{i,\perp} \neq \boldsymbol{0}$; however,
reflecting $\boldsymbol{k}$ across the hyperplane orthogonal
to $\boldsymbol{v}_{i,\perp}$ reverses the sign of
$\boldsymbol{v}_{i,\perp} \cdot \boldsymbol{k}$ while leaving
the angular measure and every remaining propagator
$\Delta_k(v_j)$ ($j \neq i$) invariant. Consequently,
the odd term always integrates to zero:
\eq 
\int \mathrm{d}\Omega_k \, (\boldsymbol{v}_{i,\perp} \cdot \boldsymbol{k})
\, \Delta_k(v_1,\ldots,\widehat{v_i},\ldots,v_n) = 0\,.
\label{eq:rn_odd}
\en
Integrating Eq.~\eqref{eq:rn_product} therefore yields the exact
numerator reduction identity:
\eq 
\begin{aligned}
&I_{1,\ldots,-1,\ldots,1}^{(m)}(v_1,\ldots,v_n,\varepsilon)\\
&\quad = \left(1 - \sum\limits_{\substack{j=1\,j\ne i}}^n \beta^{(n,a)}_{ij}\right)
I_{1,\ldots,1}^{(m_{,\widehat{i}})}
(v_1,\ldots,\widehat{v_i},\ldots,v_n,\varepsilon)\\
&\qquad + \sum\limits_{\substack{j=1\,j\ne i}}^n\beta^{(n,a)}_{ij}
I_{1,\ldots,1}^{(m_{,\widehat{i},\widehat{j}})}
(v_1,\ldots,\widehat{v_i},\ldots,\widehat{v_j},\ldots,v_n,\varepsilon)\,,
\end{aligned}
\label{eq:rn_linear_num}
\en
where the hats on $m$ indicate the corresponding omissions from
the count of massive propagators, and the empty product integrates to $I_0(\varepsilon)$,
defined in Eq.~\eqref{eq:I0_master}.

\section{Reduction relations}
\label{sec:reduction_relations}

\subsection{Integrated linear and quadratic relations}
\label{sec:integrated_reduction_relations}

Integrating Eqs.~\eqref{eq:rn_resolved_linear_den}
and~\eqref{eq:rn_resolved_quad_den} over the angular
measure~\eqref{eq:measure} and applying Eq.~\eqref{eq:rn_linear_num}
to the numerator terms yields the integrated master recurrences. 
For the linear relation, every propagator product integrates directly
to a scalar angular integral with unit propagator powers:
\eq 
\label{eq:integrated_linear}
\begin{aligned}
 &\left(\det G-\sum_{r=n+1}^4\sum_{j=1}^4 C^{(n,a)}_{rj}\right)
    I_{1,\ldots,1}^{(m)}(v_1,\ldots,v_n,\varepsilon)\\
 &\quad=\sum_{i=1}^n\left(\sum_{j=1}^4 C^{(n,a)}_{ij}\right)
    I_{1,\ldots,1}^{(m_{\,\widehat i})}
      (v_1,\ldots,\widehat{v_i},\ldots,v_n,\varepsilon)\,.
\end{aligned}
\en

For the quadratic relation, the factor $\rho_\perp^{(a)}$ on the left-hand
side shifts the spacetime dimension from $D$ to
$D+2$ ($\varepsilon \to \varepsilon - 1$) according to
Eq.~\eqref{eq:d_shift_rank}. Substituting Eq.~\eqref{eq:rn_linear_num}
on the right-hand side and grouping terms by surviving denominators gives
\eq\label{eq:integrated_quad}
\begin{aligned}
 &(\det G)\,\frac{3-a-2\varepsilon}{1-2\varepsilon}\,
    I_{1,\ldots,1}^{(m)}(v_1,\ldots,v_n,\varepsilon-1)\\
 &\quad=\sum_{i=1}^n
    \left[
       C^{(n,a)}_{ii}
       \left(1-\sum_{\substack{j=1\\j\ne i}}^n
                   \beta^{(n,a)}_{ij}\right)
       +2\sum_{r=n+1}^4 C^{(n,a)}_{ir}
    \right]
    I_{1,\ldots,1}^{(m_{\,\widehat i})}
      (v_1,\ldots,\widehat{v_i},\ldots,v_n,\varepsilon)\\
 &\quad+\sum_{i=1}^{n-1}\sum_{j=i+1}^n
    \left[
       2C^{(n,a)}_{ij}
       +C^{(n,a)}_{ii}\beta^{(n,a)}_{ij}
       +C^{(n,a)}_{jj}\beta^{(n,a)}_{ji}
    \right]\\
 &\hspace{6em}\times
    I_{1,\ldots,1}^{(m_{\,\widehat i\,\widehat j})}
      (v_1,\ldots,\widehat{v_i},\ldots,\widehat{v_j},\ldots,v_n,\varepsilon)\\
 &\quad+\left(\sum_{r,t=n+1}^4 C^{(n,a)}_{rt}\right)
    I_{1,\ldots,1}^{(m)}(v_1,\ldots,v_n,\varepsilon)\,.
\end{aligned}
\en 

We now specialize Eqs.~\eqref{eq:integrated_linear}
and~\eqref{eq:integrated_quad} to four, three, two,
and one denominators.

\subsection{Four-denominator case}
\label{sec:reduction_four_denominators}

The four linearly independent external four-vectors $v_1,\ldots,v_4$
form a basis of $\mathbb{R}^{1,3}$ with spatial rank $a = 3$.
In the formulas below, the subscript of $m$ lists the labels of
the surviving denominators in their original order
(e.g., $m_{\,\widehat{2}\,\widehat{4}} = m_{13}$ and $m_{1234} = m$).

\paragraph{Linear relation.}
Introducing the cofactor row sums
\begin{equation}
w_i := \sum_{r=1}^4 C^{(4,3)}_{ir} \qquad (i = 1,\ldots,4)\,,
\label{eq:w_i_def_sec6}
\end{equation}
which satisfy $\sum_{i=1}^4 w_i = \det G$ (see Appendix~\ref{app:lwz}),
Eq.~\eqref{eq:integrated_linear} takes the compact form
\begin{equation}
I_{1,1,1,1}^{(m_{1234})}(v_1,v_2,v_3,v_4,\varepsilon)
= \sum_{i=1}^4 \frac{w_i}{\det G}\,
I_{1,1,1}^{(m_{\,\widehat{i}})}(v_1,\ldots,\widehat{v_i},\ldots,v_4,\varepsilon)\,.
\label{eq:sector_four_linear}
\end{equation}
This reproduces the four-to-three partial-fractioning
lemma~\eqref{eq:LWZ_lemma_general} at fixed $D$
(see Eq.~\eqref{eq:lwz_weights_explicit} in Appendix~\ref{app:lwz}).

\paragraph{Quadratic relation.}
In the rest-frame kinematics of Sec.~\ref{sec:general4},
Eq.~\eqref{eq:spatial_momentum_conservation} provides
a linear dependence among the four spatial vectors with
nonzero coefficients. Since this dependence is unique
up to normalization, removing any one vector preserves
the spatial rank, $a_{\,\widehat i}=a=3$, and hence
$w_i\neq0$ for every $i$. Defining the symmetric two-index combinations
\begin{equation}
\widetilde{C}_{ij}^{(4,3)} := 2C^{(4,3)}_{ij}
- C^{(4,3)}_{ii}\frac{w_j}{w_i}
- C^{(4,3)}_{jj}\frac{w_i}{w_j}
\qquad (1 \le i < j \le 4)\,,
\label{eq:C_tilde_four}
\end{equation}
and using Eqs.~\eqref{eq:beta}
and~\eqref{eq:beta_weight_dependent}
in Eq.~\eqref{eq:integrated_quad}, we obtain
\begin{equation}
\begin{aligned}
I_{1,1,1,1}^{(m_{1234})}(v_1,v_2,v_3,v_4,\varepsilon-1)
&= -\frac{1-2\varepsilon}{2\varepsilon\,\det G}
\Biggl\{
\sum_{i=1}^4 \frac{(\det G)C^{(4,3)}_{ii}}{w_i}\,
I_{1,1,1}^{(m_{\,\widehat{i}})}(v_1,\ldots,\widehat{v_i},\ldots,v_4,\varepsilon)\\
&\qquad\qquad\quad
+ \sum_{1 \le i < j \le 4} \widetilde{C}_{ij}^{(4,3)}\,
I_{1,1}^{(m_{\,\widehat{i}\,\widehat{j}})}(v_1,\ldots,\widehat{v_i},\ldots,\widehat{v_j},\ldots,v_4,\varepsilon)
\Biggr\}\,.
\end{aligned}
\label{eq:sector_four_quad}
\end{equation}

\subsection{Three-denominator case}
\label{sec:reduction_three_denominators}

For three independent external four-vectors, Eq.~\eqref{eq:a_two_cases}
allows spatial rank $a = 3$ or $a = 2$, with cofactors listed
in Appendix~\ref{app:cofactors_explicit}.

\subsubsection{Three independent spatial directions
  \texorpdfstring{$(a=3)$}{a = 3}}

Here $\boldsymbol{v}_1,\boldsymbol{v}_2,\boldsymbol{v}_3$
span $\mathbb{R}^3$, and $v_4^{\rm aux} = e_0$.

\paragraph{Linear relation.}
By Eq.~\eqref{eq:aux_rank_rowsums}, the first three cofactor
row sums vanish and the fourth equals $\det G$.
The linear relation reduces to $1 = \Delta_k^{-1}(e_0) = 1$,
reflecting the impossibility of a three-to-two partial
fractioning of the form~\eqref{eq:LWZ_lemma_general}
when $\boldsymbol{v}_1,\boldsymbol{v}_2,\boldsymbol{v}_3$
are linearly independent.

\paragraph{Quadratic relation.}
Omitting any vector leaves $a_{\,\widehat{i}} = 2$.
Using $\beta^{(3,3)}_{ij} = -C^{(3,3)}_{ij}/C^{(3,3)}_{ii}$
and $1 - \sum\limits_{j\ne i}\beta^{(3,3)}_{ij} = -C^{(3,3)}_{i4}/C^{(3,3)}_{ii}$
in Eq.~\eqref{eq:integrated_quad} cancels
all one-denominator terms and yields
\begin{equation}
\begin{aligned}
 &I_{1,1,1}^{(m_{123})}(v_1,v_2,v_3,\varepsilon-1)\\
  &\quad=-\frac{1-2\varepsilon}{2\varepsilon\,\det G}
  \Biggl\{C^{(3,3)}_{14}I_{1,1}^{(m_{23})}(v_2,v_3,\varepsilon)
       +C^{(3,3)}_{24}I_{1,1}^{(m_{13})}(v_1,v_3,\varepsilon)
       +C^{(3,3)}_{34}I_{1,1}^{(m_{12})}(v_1,v_2,\varepsilon)\\
 &\qquad+C^{(3,3)}_{44}I_{1,1,1}^{(m_{123})}(v_1,v_2,v_3,\varepsilon)\Biggr\}\,.
\end{aligned}
\label{eq:sector_three_ind_quad}
\end{equation}

\subsubsection{Coplanar spatial vectors \texorpdfstring{$(a=2)$}{a = 2}}

Here $\boldsymbol{v}_1,\boldsymbol{v}_2,\boldsymbol{v}_3$
span a plane, and $v_4^{\rm aux} = (1,\boldsymbol{e}_3)$.

\paragraph{Linear relation.}
By Eq.~\eqref{eq:aux_rank_rowsums}, Eq.~\eqref{eq:integrated_linear} becomes
\begin{equation}
\begin{aligned}
 I_{1,1,1}^{(m_{123})}(v_1,v_2,v_3,\varepsilon)
 ={}&\frac{C^{(3,2)}_{14}}{\det G}I_{1,1}^{(m_{23})}(v_2,v_3,\varepsilon)
    +\frac{C^{(3,2)}_{24}}{\det G}I_{1,1}^{(m_{13})}(v_1,v_3,\varepsilon)\\
 &+\frac{C^{(3,2)}_{34}}{\det G}I_{1,1}^{(m_{12})}(v_1,v_2,\varepsilon)\,,
\end{aligned}
\label{eq:sector_three_dep_linear}
\end{equation}
reproducing the three-to-two partial-fractioning
lemma~\eqref{eq:lwz_cof_rel}.

\paragraph{Quadratic relation.}
A surviving pair may span a plane ($a_{\,\widehat{i}} = 2$)
or a line ($a_{\,\widehat{i}} = 1$). For $i,j=1,2,3$ with $j\ne i$, we introduce the abbreviations
\begin{equation}
  \kappa_i^{(3,2)} := \frac{a_{\,\widehat{i}} - 1}{C^{(3,2)}_{i4}
    + (2 - a_{\,\widehat{i}})C^{(3,2)}_{ii}}\,,
\qquad
D_{ij}^{(3,2)} := C^{(3,2)}_{ij}C^{(3,2)}_{i4} - C^{(3,2)}_{ii}C^{(3,2)}_{j4}\,.
\label{eq:kappa_D_32}
\end{equation}
Using Eqs.~\eqref{eq:beta_unified}
and~\eqref{eq:beta_weight_sum}, together with
$C_{44}^{(3,2)}=-\det G$ from
Appendix~\ref{app:cofactors_explicit}, and eliminating
$I_{1,1,1}^{(m_{123})}(v_1,v_2,v_3,\varepsilon)$
by means of Eq.~\eqref{eq:sector_three_dep_linear},
we obtain
\begin{equation}
\begin{aligned}
I_{1,1,1}^{(m_{123})}(v_1,v_2,v_3,\varepsilon-1)
&= \frac{1}{\det G}\sum_{i=1}^3 \Biggl\{
C^{(3,2)}_{i4}\,I_{1,1}^{(m_{\,\widehat{i}})}
(v_1,\ldots,\widehat{v_i},\ldots,v_3,\varepsilon)\\
&\quad + \kappa_i^{(3,2)}\Biggl[
  (\det G)C^{(3,2)}_{ii}\,I_{1,1}^{(m_{\,\widehat{i}})}
  (v_1,\ldots,\widehat{v_i},\ldots,v_3,\varepsilon)\\
&\qquad\qquad + \sum_{\substack{j=1 \\ j \neq i}}^3 D_{ij}^{(3,2)}\,
  I_1^{(m_{\,\widehat{i}\,\widehat{j}})}
  (v_1,\ldots,\widehat{v_i},\ldots,\widehat{v_j},\ldots,v_3,\varepsilon)
\Biggr]\Biggr\}\,.
\end{aligned}
\label{eq:sector_three_dep_quad}
\end{equation}

\subsection{Two-denominator case}
\label{sec:reduction_two_denominators}

For two independent external four-vectors,
the spatial rank is $a = 2$ or $a = 1$, with
$v_3^{\rm aux} = (1,\boldsymbol{e}_3)$ and
cofactors from Appendix~\ref{app:cofactors_explicit}.

\subsubsection[Two independent spatial directions (a=2)]
              {Two independent spatial directions ($a=2$)}
Here $v_4^{\rm aux} = e_0$, the linear relation
reduces to $1 = 1$,
and Eq.~\eqref{eq:integrated_quad} yields
\begin{equation}
\begin{aligned}
I_{1,1}^{(m_{12})}(v_1,v_2,\varepsilon-1)
={}&\frac{C^{(2,2)}_{14}}{\det G}I_1^{(m_{2})}(v_2,\varepsilon)
+\frac{C^{(2,2)}_{24}}{\det G}I_1^{(m_{1})}(v_1,\varepsilon)\\
&+\left(1+\frac{C^{(2,2)}_{44}}
{\det G}\right)I_{1,1}^{(m_{12})}(v_1,v_2,\varepsilon)\,.
\end{aligned}
\label{eq:sector_two_ind_quad}
\end{equation}

\subsubsection{Collinear spatial vectors \texorpdfstring{$(a=1)$}{a = 1}}

Here $v_4^{\rm aux} = (1,\boldsymbol{e}_2)$, and the linear
relation~\eqref{eq:integrated_linear} gives
the two-to-one partial-fractioning identity
\begin{equation}
I_{1,1}^{(m_{12})}(v_1,v_2,\varepsilon)
= \frac{C^{(2,1)}_{14}}{\det G} I_1^{(m_{2})}(v_2,\varepsilon)
+\frac{C^{(2,1)}_{24}}{\det G} I_1^{(m_{1})}(v_1,\varepsilon)\,.
\label{eq:sector_two_dep_linear}
\end{equation}
For the quadratic relation, the remaining spatial vector
may be nonzero ($a_{\,\widehat i}=1$) or vanish
($a_{\,\widehat i}=0$). To cover both possibilities,
we use Eqs.~\eqref{eq:beta_unified}
and~\eqref{eq:beta_weight_sum} and introduce
\begin{equation}
  \kappa_i^{(2,1)} := \frac{a_{\,\widehat{i}}\,C^{(2,1)}_{ii}}{C^{(2,1)}_{i4}
    + (1 - a_{\,\widehat{i}})C^{(2,1)}_{ii}}
\qquad (i = 1,2)\,.
\label{eq:kappa_21}
\end{equation}
The quadratic relation~\eqref{eq:integrated_quad} reads
\begin{equation}
\begin{aligned}
I_{1,1}^{(m_{12})}(v_1,v_2,\varepsilon-1)
&= \frac{1-2\varepsilon}{(2-2\varepsilon)\det G}
\Biggl\{
\sum_{i=1}^2 \left(2C^{(2,1)}_{i4} + \kappa_i^{(2,1)}\det G\right)
I_1^{(m_{3-i})}(v_{3-i},\varepsilon)\\
&\qquad\qquad\qquad
- (\det G)\left(1 + \kappa_1^{(2,1)} + \kappa_2^{(2,1)}\right)I_0(\varepsilon)
\Biggr\}\,.
\end{aligned}
\label{eq:sector_two_dep_quad}
\end{equation}

\subsection{One-denominator case}
\label{sec:reduction_one_denominator}

With a single denominator, the projection sum
in Eq.~\eqref{eq:rn_linear_num} is empty, and the cofactors are given
in Appendix~\ref{app:cofactors_explicit}.

\subsubsection{Nonzero spatial part \texorpdfstring{$(a=1)$}{a = 1}}

The linear relation reduces to $1 = 1$, while the quadratic relation yields
the dimensional-shift formula for the basic single-denominator integral:
\begin{equation}
I_1^{(m_{1})}(v_1,\varepsilon-1)
=\frac{1-2\varepsilon}{(2-2\varepsilon)\det G}
\left[(1+\det G)I_1^{(m_{1})}(v_1,\varepsilon)-I_0(\varepsilon)\right]\,.
\label{eq:sector_one_ind_quad}
\end{equation}

\subsubsection[Vanishing spatial part (a=0)]
              {Vanishing spatial part ($a=0$)}

Here $v_1 = e_0$, $\Delta_k(e_0) = 1$, and
\begin{equation}
I_1^{(1)}(e_0,\varepsilon) = I_0(\varepsilon)\,,
\qquad
I_1^{(1)}(e_0,\varepsilon-1) =
\frac{1-2\varepsilon}{3-2\varepsilon}I_0(\varepsilon)\,,
\label{eq:sector_one_dep_quad}
\end{equation}
reproducing the $a=0$ dimensional shift of the angular
measure in Eq.~\eqref{eq:d_shift_rank}.

\section{Generalization to an arbitrary number of external
  momenta \texorpdfstring{$N$}{N}}
\label{sec:general_N}

The Gram-matrix formalism developed in previous sections is not restricted
to four-dimensional external kinematics ($N \le 4$). In multi-jet or
multi-particle processes with an arbitrary number $N$ of fixed external
momenta $p_1,\ldots,p_N$, momentum conservation in the rest frame of $P$
leaves at most $N - 1$ linearly independent spatial directions.
By rotational invariance in $D - 1$ spatial dimensions, all normalized
external vectors $v_1,\ldots,v_n$ ($n \le N$) can be oriented inside
an $(M+1)$-dimensional Minkowski subspace
$\mathbb{R}^{1,M} \subset \mathbb{R}^{1,D-1}$ with $M = \max(3, N-1)$,
so that their evanescent components in $\mathbb{R}^{D-1-M}$ vanish
identically. In this general setting, the spatial rank
$a = \dim\mathrm{span}(\boldsymbol{v}_1,\ldots,\boldsymbol{v}_n) \le \min(n,M)$
still takes only the two values $a = n$ (independent spatial momenta) or
$a = n - 1$ (dependent spatial momenta). The integration measure over
the $a$ resolved spherical angles $\theta_1,\ldots,\theta_a$ retains
the exact form of Eq.~\eqref{eq:measure}:
\eq 
  \mathrm{d}\Omega_k = \frac{\Omega_{D-2-a}}{\Omega_{D-4}}\prod_{i=1}^{a}
  \mathrm{d}\theta_i \, \sin^{D-2-i}\theta_i\,,
\en
and the squared perpendicular momentum component $\rho_\perp^{(a)}
= 1 - \sum\limits_{r=1}^a k_r^2 = \prod\limits_{i=1}^a \sin^2\theta_i$ satisfies
the universal dimensional-shift identity
\eq
\int \mathrm{d}\Omega_k \,\rho_\perp^{(a)}\prod_{i=1}^n \Delta_k(v_i)^{j_i}
= \frac{D-1-a}{D-3} \, I_{j_1,\ldots,j_n}^{(m)}(v_1,\ldots,v_n,\varepsilon-1)\,.
\label{eq:d_shift_general_N}
\en
For $n=M+1$, the linearly independent external vectors
already form a basis of $\mathbb R^{1,M}$, and no
auxiliary vectors are required.
For $n\leq M$, we complete the set of external vectors
to a basis of $\mathbb R^{1,M}$ by adjoining $M+1-n$
auxiliary vectors according to
\eq
v_j^{\rm aux}=(1,\boldsymbol e_j)
\quad (j=n+1,\ldots,M)\,,
\qquad
v_{M+1}^{\rm aux}
=\big(1,(n-a)\boldsymbol e_n\big)\,.
\en
For $n\leq M$, the resulting $(M+1)\times(M+1)$
Gram matrix $G$ has the block structure
\eq
G = \begin{pmatrix}
G{\rm ext} & J_{n \times (M+1-n)} \\
J_{(M+1-n) \times n} & G_{\rm aux}  \\
\end{pmatrix}\,,
\qquad
\Delta = \bigl(\Delta_k^{-1}(v_1),\ldots,\Delta_k^{-1}(v_n),
\underbrace{1,\ldots,1}_{M+1-n}\bigr)^{\rm T}\,,
\en
where all entries of $J$ equal $1$ and $G{\rm aux}$ is
the $(M+1-n)\times(M+1-n)$ auxiliary Gram block with diagonal
$(0,\ldots,0,a-n+1)$ and off-diagonal entries equal to $1$.
Repeating the derivation of Sec.~\ref{sec:gram_relations}
word for word in $\mathbb{R}^{1,M}$ yields the exact same
matrix identities:
\eq 
\mathbf{1}_{M+1}^{\rm T} G^{-1}\Delta = 1\,,
\quad
\Delta^{\rm T} G^{-1} \Delta = \rho_\perp^{(a)}\,.
\label{eq:general_N_master_identities}
\en

For $a=n-1$, the time direction $e_0$ lies in the span
of the external vectors. Consequently, the coefficients
of the auxiliary vectors in its expansion vanish, and
the argument of Appendix~\ref{app:lwz} extends directly
to the $(M+1)$-dimensional basis. The linear relation
therefore yields
\begin{equation}
\begin{aligned}
 &\Delta_k(v_1,\ldots,v_n)\\
 &\quad=
 \sum_{i=1}^n
 \left(\sum_{r=1}^{M+1}(G^{-1})_{ir}\right)
 \Delta_k(v_1,\ldots,\widehat{v_i},\ldots,v_n)\,.
\end{aligned}
\label{eq:general_N_linear}
\end{equation}

We now consider the case $a=n$, in which the spatial
parts of the external vectors are linearly independent.
In the rest-frame kinematics of Sec.~\ref{sec:general_def},
this requires $n<N$, owing to the spatial momentum-conservation
constraint~\eqref{eq:spatial_momentum_conservation}.
The following derivation also applies to general angular
integrals with $n$ independent spatial directions,
irrespective of their particular phase-space origin.

In this case, the auxiliary vector
$v_{M+1}^{\rm aux}=e_0$ sets the bottom-right entry
of $G_{\rm aux}$ to $a-n+1=1$. Letting $m' := M + 1 - n \ge 1$,
the $m' \times m'$ auxiliary block and its exact inverse take the form
\begin{equation}
G_{\rm aux} =
\begin{pmatrix}
0 & \cdots & 1 & 1 \\
\vdots & \ddots & \vdots & \vdots \\
1 & \cdots & 0 & 1 \\
1 & \cdots & 1 & 1
\end{pmatrix}\,,
\qquad
G_{\rm aux}^{-1} =
\begin{pmatrix}
-I_{m'-1} & \mathbf{1}_{m'-1} \\
\mathbf{1}_{m'-1}^{\rm T} & 2 - m'
\end{pmatrix}\,,
\label{eq:G_aux_inv_general_N}
\end{equation}
where $I_{m'-1}$ is the $(m'-1)\times(m'-1)$ identity matrix and
$\mathbf{1}_{m'-1} = (1,\ldots,1)^{\rm T}$. In particular,
$G_{\rm aux}^{-1}\mathbf{1}_{m'} = (0,\ldots,0,1)^{\rm T}$ and
$\mathbf{1}_{m'}^{\rm T} G_{\rm aux}^{-1}\mathbf{1}_{m'} = 1$ for any $m' \ge 1$.
Consequently, $J_{n \times m'} G_{\rm aux}^{-1} J_{m' \times n}
= \mathbf{1}_n \mathbf{1}_n^{\rm T}$, and the Schur complement of
$G_{\rm aux}$ in $G$ simplifies to
\begin{equation}
S = G_{\rm ext} - J_{n \times m'} G_{\rm aux}^{-1} J_{m' \times n}
= G_{\rm ext} - \mathbf{1}_n \mathbf{1}_n^{\rm T}
= -\boldsymbol{G}_{\rm ext}\,,
\label{eq:schur_complement_general_N}
\end{equation}
where $(\boldsymbol{G}_{\rm ext})_{ij}
= \boldsymbol{v}_i \cdot \boldsymbol{v}_j$
is the invertible $n \times n$ Euclidean spatial Gram matrix.
The details of this derivation are given in
Appendix~\ref{app:schur_general_N}. 
Applying the block-matrix inversion formula to
Eq.~\eqref{eq:general_N_master_identities}
with $\Delta = (\boldsymbol{\Delta}_n^{\rm T}, \mathbf{1}_{m'}^{\rm T})^{\rm T}$,
where $(\boldsymbol{\Delta}_n)_i = \Delta_k^{-1}(v_i)$, yields for $a = n$:
\begin{equation}
\Delta^{\rm T} G^{-1} \Delta
= 1 - \sum_{i,j=1}^n \bigl(\boldsymbol{G}_{\rm ext}^{-1}\bigr)_{ij}
\bigl(1 - \Delta_k^{-1}(v_i)\bigr)\bigl(1 - \Delta_k^{-1}(v_j)\bigr)
= \rho_\perp^{(n)} \,.
\label{eq:quad_general_N_schur}
\end{equation}
Expanding the product on the left-hand side
of Eq.~\eqref{eq:quad_general_N_schur},
multiplying by $\Delta_k(v_1,\ldots,v_n)$, and integrating
over $\mathrm{d}\Omega_k$
via Eq.~\eqref{eq:rn_linear_num} eliminates the diagonal numerator terms
$I_{1,\ldots,-1,\ldots,1}^{(m)}$. For $a = n$, Euclidean orthogonality of
$\boldsymbol{v}_{i,\perp} = \boldsymbol{v}_i
- \sum\limits_{\ell \neq i}\beta_{i\ell}^{(n,n)}\boldsymbol{v}_\ell$
to all $\boldsymbol{v}_r$ ($r \neq i$) implies
\begin{equation}
\beta_{i\ell}^{(n,n)} = -\frac{\bigl(\boldsymbol{G}_{\rm ext}^{-1}\bigr)_{i\ell}}
{\bigl(\boldsymbol{G}_{\rm ext}^{-1}\bigr)_{ii}}
\qquad (\ell \neq i)\,,
\label{eq:beta_general_N_indep}
\end{equation}
so that $(\boldsymbol{G}_{\rm ext}^{-1})_{ii}\beta_{i\ell}^{(n,n)}
= -\bigl(\boldsymbol{G}_{\rm ext}^{-1}\bigr)_{i\ell}$.
As a result, all $(n-2)$-denominator integrals
$I_{1,\ldots,1}^{(m_{\,\widehat{i}\,\widehat{j}})}$ cancel identically between the
diagonal and off-diagonal sums, yielding a remarkably compact algebraic proof
of the general $n$-denominator dimensional-shift identity~\cite{Haug:2025sre}:
\begin{equation}
\begin{aligned}
\frac{D-1-n}{D-3}\,I_{1,\ldots,1}^{(m)}(v_1,\ldots,v_n,\varepsilon-1)
&= \left(1 - \sum_{i,j=1}^n \bigl(\boldsymbol{G}_{\rm ext}^{-1}\bigr)_{ij}\right)
I_{1,\ldots,1}^{(m)}(v_1,\ldots,v_n,\varepsilon)\\
&\quad + \sum_{i=1}^n \left(\sum_{j=1}^n
  \bigl(\boldsymbol{G}_{\rm ext}^{-1}\bigr)_{ij}\right)
I_{1,\ldots,1}^{(m_{\,\widehat{i}})}(v_1,\ldots,\widehat{v_i},\ldots,v_n,\varepsilon)\,.
\end{aligned}
\label{eq:general_N_dim_shift}
\end{equation}

To make contact with the notation of
Ref.~\cite{Haug:2025sre}, recall that
\eq
    X_n=(-1)^{n-1}\det G_{\rm ext}\,,
    \qquad
    Y_n=\det\boldsymbol G_{\rm ext}\,.
\en
Since $G_{\rm ext}=\mathbf1_n\mathbf1_n^{\rm T}
-\boldsymbol G_{\rm ext}$, the matrix determinant lemma
and Cramer's rule imply
\eq
\begin{aligned}
    1-\sum_{i,j=1}^n
    (\boldsymbol G_{\rm ext}^{-1})_{ij}
    &=-\frac{X_n}{Y_n}\,,\\
    \sum_{j=1}^n
    (\boldsymbol G_{\rm ext}^{-1})_{ij}
    &=\frac{X_{n,\bar i}}{Y_n}\,.
\end{aligned}
\label{eq:HSW_correspondence}
\en
Substituting these expressions into
Eq.~\eqref{eq:general_N_dim_shift} and solving for the
$n$-denominator integral in $D$ dimensions reproduces
Eq.~(4.2) of Ref.~\cite{Haug:2025sre} for $X_n\ne0$.

For $n = 1, 2, 3$ with $a = n$, Eq.~\eqref{eq:general_N_dim_shift}
immediately reproduces Eqs.~\eqref{eq:sector_one_ind_quad},
\eqref{eq:sector_two_ind_quad}, and~\eqref{eq:sector_three_ind_quad},
respectively. This demonstrates that our linear-algebraic framework unifies
all dimensional-shift and partial-fractioning relations for arbitrary
$n$ and $N$ without invoking IBP systems.

\section{Conclusion}
\label{sec:conclusion}

We have formulated a unified, purely algebraic framework for
the partial fractioning and dimensional reduction of multi-denominator
angular integrals in $D = 4 - 2\varepsilon$ dimensions.
Building upon the normalization and geometric partial-fractioning
approach of Ref.~\cite{Lyubovitskij:2021ges}, we embedded $n$ normalized
external four-momenta into a non-degenerate Minkowski basis completed
with auxiliary vectors along the unresolved spatial directions.
From the two fundamental kinematic constraints --- temporal normalization
$k^0 = 1$ and the massless on-shell condition $k^2 = 0$ --- we derived
two exact Gram-matrix identities: a \textbf{\emph{linear relation}}
$\mathbf{1}^{\rm T} G^{-1}\Delta = 1$ at fixed dimension $D$,
and a \textbf{\emph{quadratic relation}} $\Delta^{\rm T} G^{-1}\Delta = \rho_\perp^{(a)}$
relating integrals in $D$ and $D+2$ dimensions
($\varepsilon \to \varepsilon - 1$).
Our analysis reveals a clear structural dichotomy governed by
the spatial rank $a = \dim\mathrm{span}(\boldsymbol{v}_1,
\ldots,\boldsymbol{v}_n) \in {n-1, n}$:
\begin{itemize}
\item When the spatial momenta are linearly dependent ($a = n-1$),
  the \textbf{\emph{linear relation}} directly reproduces the rotationally invariant
  partial-fractioning lemma of Ref.~\cite{Lyubovitskij:2021ges} and
  provides closed-form expressions for all reduction weights in
  terms of Gram-matrix cofactors.
\item When the spatial momenta are linearly independent ($a = n$)
  and partial fractioning at fixed $D$ is impossible, the \textbf{\emph{quadratic
  relation}} combined with orthogonal projection and reflection symmetry
  eliminates single inverse propagators in the numerator and
  yields explicit dimensional-shift and denominator-reduction
  recurrences without solving integration-by-parts (IBP) systems.
\end{itemize}
We presented explicit, ready-to-use reduction formulas for all sectors
with $n \le 4$ denominators and
proved that the formalism generalizes directly to an arbitrary
number $N$ of external momenta, yielding a first-principles algebraic
proof of the general $n$-denominator dimensional-shift identity.

\section*{Acknowledgment}

E.R acknowledges the JINR ``START" student program, within the framework of which many calculations were performed and implemented in close collaboration with colleagues.
This work was funded by FONDECYT (Chile) under
Grants No.~1230160 and No.~1240066, and by the ANID$-$Millennium Science Initiative Program$-$ICN2019$_-$044 (Chile).

\appendix

\section{Cofactors of the Gram matrix and projection coefficients}
\label{app:gram_cofactors}

\subsection{Cofactors for \texorpdfstring{$n$}{n} denominators}
\label{app:gram_cofactors_completed}

In this appendix we give explicit expressions for the determinant
and the cofactors of the Gram matrix $G = (v_{ij})_{i,j=1}^4$,
introduced in Eqs.~\eqref{eq:master_c} and~\eqref{eq:G_through_C}.
Here $v_1,\ldots,v_4$ is a basis of $\mathbb{R}^{1,3}$ whose first $n$
vectors are the normalized external momenta appearing in the denominators,
while for $n < 4$ the remaining $4-n$ vectors are auxiliary,
chosen as in Sec.~\ref{sec:auxiliary_vectors_procedure}.
We label the cofactors $C^{(n,a)}_{ij}$ because $n$ and the spatial
rank $a$ together fix all auxiliary entries of $G$.
Let $G^{(i|j)}$ be the submatrix obtained by deleting row $i$ and
column $j$ of $G$. The cofactors are defined by
\eq
C^{(n,a)}_{ij} = (-1)^{i+j} \, \det G^{(i|j)}\,,\qquad
C^{(n,a)}_{ji} = C^{(n,a)}_{ij}\,,
\en
and satisfy the cofactor identity
\eq 
\label{eq:cofactor_det_identity}
\sum\limits_{r=1}^4 C^{(n,a)}_{ir} \, v_{rj} = (\det G) \, \delta_{ij}\,.
\en

\paragraph{Entries fixed by the auxiliary vectors.}

For $1\leq n\leq3$, the entries involving auxiliary vectors
are fixed by Eqs.~\eqref{eq:aux_completion_rule}
and~\eqref{eq:v44_na}:
\eq 
\begin{aligned}
v_{ir} &= 1 &&(1 \le i \le n < r \le 4)     \,, \\
v_{rt} &= 1 - \delta_{rt} &&(n < r,t \le 3) \,, \\
v_{r4} &= 1 &&(n < r \le 3)                \,, \\
v_{44} &= 1 + a - n                        \,.
\end{aligned}
\label{eq:aux_products}
\en
Setting $j = 4$ in Eq.~\eqref{eq:cofactor_det_identity} yields
the cofactor row sums entering the linear
relation~\eqref{eq:rn_resolved_linear}:
\eq
\sum_{r=1}^4 C^{(n,a)}_{ir}
=(n-a)\,C^{(n,a)}_{i4}+(\det G)\,\delta_{i4}\,,
\qquad 1\leq i\leq4\,,\quad n<4\,.
\label{eq:aux_rank_rowsums}
\en
For $a = n$ only the fourth row sum survives and equals $\det G$.
For $a = n - 1$ the row sums of the external vectors
are $C^{(n,n-1)}_{i4}$, while those of the auxiliary vectors vanish.

\subsection{Projection coefficients for the numerator reduction}
\label{app:projection_coefficients}
In this appendix we express the projection coefficients $\beta^{(n,a)}_{ij}$
in Eq.~\eqref{eq:rn_projection} in terms of the cofactors $C^{(n,a)}_{ij}$
introduced in Appendix~\ref{app:gram_cofactors_completed}.

After $\Delta_k(v_i)$ has cancelled, the remaining $n-1$ denominators resolve
the span of $\boldsymbol v_1,\ldots,\widehat{\boldsymbol v_i},\ldots,
\boldsymbol v_n$. We denote its dimension by
\begin{equation}
 a_{\,\widehat i}:=
 \dim\operatorname{span}
   (\boldsymbol v_1,\ldots,\widehat{\boldsymbol v_i},\ldots,\boldsymbol v_n)\,.
 \label{eq:rn_surviving_nullity}
\end{equation}
Since removing one vector can lower the spatial rank by at most one,
$a_{\,\widehat i}=a$ or $a_{\,\widehat i}=a-1$.
If $a_{\,\widehat i}=a$, the remaining spatial vectors still span
$\mathbb R_{\rm res}^{(a)}$, so $\boldsymbol v_{i,\perp}=\boldsymbol 0$.
If $a_{\,\widehat i}=a-1$, then $\boldsymbol v_i$ lies outside their span and
$\boldsymbol v_{i,\perp}\ne\boldsymbol 0$. In this case, the linear term 
in $\boldsymbol v_{i,\perp}$ integrates to zero by the reflection
argument of~\eqref{eq:rn_odd}. 

For $n=1$, cancellation of $\Delta_k(v_1)$ leaves no denominator.
The projection sum in~\eqref{eq:rn_projection} is empty, so there
are no coefficients $\beta^{(n,a)}_{ij}$ to determine. For $2\leq n\leq4$, taking the scalar product of~\eqref{eq:rn_projection} with each remaining $\boldsymbol v_\ell$ gives:
\begin{equation}
 \sum_{\substack{j=1\\j\ne i}}^n
    \boldsymbol v_{j\ell}\,\beta^{(n,a)}_{ij}
    =\boldsymbol v_{i\ell}\,,
 \qquad 1\leq\ell\leq n,\quad \ell\ne i\,.
 \label{eq:projection_system}
\end{equation}
Substituting the notation $v_{r\ell}=1-\boldsymbol v_{r\ell}$
from~\eqref{eq:scalar_product_d} into the cofactor
identity~\eqref{eq:cofactor_det_identity} and dropping the auxiliary
spatial products, which vanish for $\ell\leq n$ by~\eqref{eq:aux_products}, yield:
\begin{equation}
 \sum_{r=1}^n C^{(n,a)}_{ir}\,
           (\boldsymbol v_{r\ell})
 =\sum_{r=1}^4 C^{(n,a)}_{ir}-(\det G)\delta_{i\ell}\,,
 \qquad 1\leq i,\ell\leq n\,.
 \label{eq:beta_master}
\end{equation}
The term $\sum_{r=1}^4 C^{(n,a)}_{ir}$ is nonzero when $a_{\,\widehat i}=a$ and vanishes when $a_{\,\widehat i}=a-1$. 

For $a_{\,\widehat i}=a-1$, the vanishing of the $i$th
cofactor row sum reduces Eq.~\eqref{eq:beta_master} to
\begin{equation}
 \left(\sum_{j=1}^n C^{(n,a)}_{ij}\boldsymbol v_j\right)
 \cdot\boldsymbol v_\ell
 =-(\det G)\delta_{i\ell}\,.
\end{equation}
The vector in parentheses is therefore orthogonal to all
remaining spatial vectors. If $C^{(n,a)}_{ii}$ were zero,
it would also belong to their span and hence vanish,
contradicting the above equation at $\ell=i$.
Thus $C^{(n,a)}_{ii}\ne0$.

Consequently, a solution of~\eqref{eq:projection_system} is easily obtained from~\eqref{eq:beta_master} and takes the following form:
\begin{equation}
 \boxed{\displaystyle
 \beta^{(n,a)}_{ij}
 =\begin{cases}
 -\dfrac{\sum_{r=1}^4 C^{(n,a)}_{jr}}
        {\sum_{r=1}^4 C^{(n,a)}_{ir}}\,, & a_{\,\widehat i}=a\,,\\[10pt]
 -\dfrac{C^{(n,a)}_{ij}}{C^{(n,a)}_{ii}}\,, & a_{\,\widehat i}=a-1\,.
 \end{cases}}
 \label{eq:beta}
\end{equation}
When the remaining spatial vectors are linearly dependent,
the orthogonal projection is unique, although its expansion
coefficients are not. Equation~\eqref{eq:beta} specifies
one such choice.

Since $1-a+a_{\,\widehat i}$ equals one in the first case and zero in the second,
the two lines of~\eqref{eq:beta} can be written as a single ratio,
\begin{equation}
 \beta^{(n,a)}_{ij}
 =-\frac{\displaystyle
        (1-a+a_{\,\widehat i})\sum_{r=1}^4 C^{(n,a)}_{jr}
        +(a-a_{\,\widehat i})C^{(n,a)}_{ij}}
       {\displaystyle
        (1-a+a_{\,\widehat i})\sum_{r=1}^4 C^{(n,a)}_{ir}
        +(a-a_{\,\widehat i})C^{(n,a)}_{ii}}\,.
 \label{eq:beta_unified}
\end{equation}

In~\eqref{eq:rn_linear_num}, the integral with $v_i$ omitted is
multiplied by $1-\sum_{j\ne i}\beta^{(n,a)}_{ij}$.
We evaluate this coefficient for $a=n$ and $a=n-1$.

\paragraph{Case $a=n$.}
The bound $a\leq3$ of Sec.~\ref{sec:general4} restricts this case to
$n<4$. The $n$ spatial vectors are independent, so removing any one
of them gives $a_{\,\widehat i}=a-1$. The fourth vector is
$v_4^{\rm aux}=e_0$, and~\eqref{eq:aux_rank_rowsums} gives
$\sum_{r=1}^4 C^{(n,n)}_{ir}=0$ for each row $i\leq n$.

To evaluate the sum over that row, recall that an auxiliary vector $v_r$
with a unit spatial part satisfies $v_{qr}=1-\delta_{qr}$ by the
construction in Sec.~\ref{sec:auxiliary_vectors_procedure}.
For such a column $r$ and an external row $i$, the cofactor
identity~\eqref{eq:cofactor_det_identity} gives, in either sector,
\begin{equation}
 C^{(n,a)}_{ir}=\sum_{q=1}^4 C^{(n,a)}_{iq}\,,
 \qquad 1\leq i\leq n<r\leq4,\quad |\boldsymbol v_r|=1\,.
 \label{eq:beta_aux_unit}
\end{equation}
For $a=n$, this gives $C^{(n,n)}_{ir}=0$ for $n<r\leq3$. The sum of
the first $n$ entries of row $i$ is therefore $-C^{(n,n)}_{i4}$.
Summing the second line of~\eqref{eq:beta} over $j\ne i$ yields
\begin{equation}
\boxed{
 1-\sum_{\substack{j=1\\j\ne i}}^n\beta^{(n,n)}_{ij}
 =\frac{\displaystyle\sum_{q=1}^n C^{(n,n)}_{iq}}{C^{(n,n)}_{ii}}
 =-\frac{C^{(n,n)}_{i4}}{C^{(n,n)}_{ii}}
 }\,.
 \label{eq:beta_weight_independent}
\end{equation}

\paragraph{Case $a=n-1$.}
The $n$ spatial vectors $\boldsymbol v_1,\ldots,\boldsymbol v_n$
span a space of dimension $n-1$. Hence there is one linear dependence
$\sum_{q=1}^n c_q\boldsymbol v_q=\boldsymbol 0$, with coefficients
$c_q$ determined up to an overall factor. Since $v_q^0=1$, the same
coefficients give $\sum_{q=1}^n c_q v_q=(\sum_{q=1}^n c_q)e_0$.
The sum $\sum_{q=1}^n c_q$ must be nonzero, since otherwise this
would be a linear dependence among the external four-vectors.
Thus $e_0$ lies in the span of $v_1,\ldots,v_n$, and the cofactor
identity~\eqref{eq:cofactor_det_identity} gives its expansion
\begin{equation}
 \sum_{q=1}^n\left(\sum_{r=1}^4 C^{(n,n-1)}_{qr}\right)v_q
 =(\det G)e_0\,.
 \label{eq:rn_cofactor_projection}
\end{equation}

Since $a_{\,\widehat i}$ can depend on the omitted vector, we sum
Eq.~\eqref{eq:beta_unified} at fixed $i$, keeping $a_{\,\widehat i}$
explicit. All terms have the same denominator. Writing the leading
one over this denominator supplies the $q=i$ term in each numerator sum,
\begin{equation}
\boxed{
 1-\sum_{\substack{j=1\\j\ne i}}^n\beta^{(n,n-1)}_{ij}
 =
 \frac{\displaystyle
   (1-a+a_{\,\widehat i})\det G
   +(a-a_{\,\widehat i})\sum_{q=1}^n C^{(n,n-1)}_{iq}}
 {\displaystyle
   (1-a+a_{\,\widehat i})\sum_{r=1}^4 C^{(n,n-1)}_{ir}
   +(a-a_{\,\widehat i})C^{(n,n-1)}_{ii}}
   }\,.
 \label{eq:beta_weight_sum}
\end{equation}

For $n=4$, momentum conservation in the rest frame of $P$ gives
$\sum_{q=1}^4 p_q^0\boldsymbol v_q=\boldsymbol 0$, with $p_q^0\ne0$
for every $q$ (see Sec.~\ref{sec:general4}).
Thus each $\boldsymbol v_i$ lies in the span of the other three,
so $a_{\,\widehat i}=a=3$ for every $i$ and
Eq.~\eqref{eq:beta_weight_sum} reduces to
\begin{equation}
 \boxed{\displaystyle
 1-\sum_{\substack{j=1\\j\ne i}}^4\beta^{(4,3)}_{ij}
 =
 \frac{\det G}
      {\displaystyle\sum_{r=1}^4 C^{(4,3)}_{ir}}}\,.
 \label{eq:beta_weight_dependent}
\end{equation}

For $n=2,3$, the spatial rank after omitting
$\boldsymbol v_i$ depends on the particular kinematic
configuration. Both $a_{\,\widehat i}=a$ and
$a_{\,\widehat i}=a-1$ are therefore possible, and
the general expression~\eqref{eq:beta_weight_sum} applies.

\subsection{Explicit determinants and cofactors for
\texorpdfstring{$n \leq 4$}{n <= 4}}
\label{app:cofactors_explicit}

Here we list the explicit determinants $\det G$ and cofactors
$C_{ij}^{(n,a)}$ for $n = 4, 3, 2, 1$ in terms of the Minkowski
scalar products $v_{ij} = v_i \cdot v_j$.

\paragraph{Four denominators ($n = 4$, $a = 3$).}

No auxiliary vectors are present ($G = G_{\rm ext}$),
and $\det G$ is the standard $4 \times 4$ Minkowski Gram determinant,
\eq
\det G = \det(v_{ij})_{i,j=1}^4\,.
\label{eq:detG_n4}
\en
All cofactors $C_{ij}^{(4,3)} = (-1)^{i+j} \det G^{(i|j)}$
are obtained from the $3 \times 3$ minors of $G_{\rm ext}$ and enter
Eqs.~\eqref{eq:sector_four_linear} and~\eqref{eq:sector_four_quad} directly.

\paragraph{Three denominators ($n = 3$, $a \in \{2,3\}$).}

With one auxiliary vector $v_4^{\rm aux} = (1, (3-a)\,\boldsymbol{e}_3)$,
the $4 \times 4$ Gram matrix reads
\eq
\label{eq:G_n3}
G = \begin{pmatrix}
v_{11} & v_{12} & v_{13} & 1 \\
v_{21} & v_{22} & v_{23} & 1 \\
v_{31} & v_{32} & v_{33} & 1 \\
1      & 1      & 1      & a - 2
\end{pmatrix}\,.
\en
Expanding along the fourth row gives
\eq
\det G = (a - 2)\,\det G_{\rm ext}
- \sum\limits_{i,j=1}^{3} C_{{\rm ext},ij}\,,
\label{eq:detG_n3}
\en
where $C_{{\rm ext},ij} = (-1)^{i+j}\,\det G_{\rm ext}^{(i|j)}$
are the cofactors of the $3 \times 3$ matrix $G_{\rm ext}$.
In particular, for $a = 3$ ($v_4^{\rm aux} = e_0$),
$\det G = -\det(\boldsymbol{v}_i \cdot \boldsymbol{v}_j)_{i,j=1}^3$
is minus the $3 \times 3$ Euclidean spatial Gram determinant,
whereas for $a = 2$ (coplanar spatial vectors),
$\det(\boldsymbol{v}_i \cdot \boldsymbol{v}_j)_{i,j=1}^3 = 0$
and $\det G = -\sum_{i,j=1}^{3} C_{{\rm ext},ij}
= -\det G_{\rm ext}$.

The relevant cofactors are, with $\{i,j,k\}=\{1,2,3\}$,
\begin{align}
  C_{ii}^{(3,a)}
  &= (a - 2)\,C_{{\rm ext},ii}
     + 2v_{jk} - v_{jj} - v_{kk}\,, \nonumber \\
  C_{ij}^{(3,a)}
  &= (a - 2)\,C_{{\rm ext},ij}
     + v_{ij} + v_{kk} - v_{ik} - v_{jk}\,, \nonumber \\
  C_{i4}^{(3,a)}
  &= -\sum_{j=1}^{3} C_{{\rm ext},ij}
     \qquad (1 \leq i \leq 3)\,, \nonumber \\
  C_{44}^{(3,a)}
  &= \det G_{\rm ext}\,.
\label{eq:cof_n3}
\end{align}
Note that for $a = 2$,
$C_{44}^{(3,2)} = \det G_{\rm ext} = -\det G \neq 0$,
while for $a = 3$, $\sum_{r=1}^{4} C_{ir}^{(3,3)} = 0$
($i = 1,2,3$) in agreement with Eq.~\eqref{eq:aux_rank_rowsums}.

\paragraph{Two denominators ($n = 2$, $a \in \{1,2\}$).}

With $v_3^{\rm aux} = (1,\boldsymbol{e}_3)$ and $v_4^{\rm aux}
= (1,(2-a)\boldsymbol{e}_2)$, the Gram matrix is
\eq
G = \begin{pmatrix}
v_{11} & v_{12} & 1 & 1 \\
v_{21} & v_{22} & 1 & 1 \\
1 & 1 & 0 & 1 \\
1 & 1 & 1 & a - 1
\end{pmatrix}\,.
\label{eq:G_n2}
\en
Its determinant and cofactors are
\eq
  \det G = (3-a)(v_{11}+v_{22}-2v_{12})
  -(v_{11}v_{22}-v_{12}^2)\,,
  \label{eq:detG_n2}
\en
\eq
\begin{aligned}
  C_{11}^{(2,a)} &= (3-a)-v_{22}\,, \qquad
  C_{22}^{(2,a)} = (3-a)-v_{11}\,, \qquad
  C_{12}^{(2,a)} = v_{12}-(3-a)\,,
\end{aligned}
\label{eq:cof_n2_phys}
\en
\eq
\begin{aligned}
  C_{14}^{(2,a)} &= v_{22}-v_{12}\,, \qquad
  C_{24}^{(2,a)} = v_{11}-v_{12}\,,\\
  C_{13}^{(2,a)} &= (2-a)(v_{22}-v_{12})\,, \qquad
  C_{23}^{(2,a)} = (2-a)(v_{11}-v_{12})\,,\\
  C_{33}^{(2,a)} &= (a-1)(v_{11}v_{22}-v_{12}^2)
                    +2v_{12}-v_{11}-v_{22}\,,\\
  C_{34}^{(2,a)} &= v_{11}+v_{22}-2v_{12}
                    -(v_{11}v_{22}-v_{12}^2)\,,\\
  C_{44}^{(2,a)} &= 2v_{12}-v_{11}-v_{22}\,.
\end{aligned}
\label{eq:cof_n2_aux}
\en
For $a = 2$ (non-collinear spatial vectors),
\eq
\begin{aligned}
\det G
&= v_{11}+v_{22}-2v_{12}-(v_{11}v_{22}-v_{12}^2)\\
&= -C_{33}^{(2,2)} = C_{34}^{(2,2)}
 = -|\boldsymbol{v}_1 \times \boldsymbol{v}_2|^2 \neq 0\,.
\end{aligned}
\en
For $a = 1$ (collinear spatial vectors),
$(1-v_{11})(1-v_{22})-(1-v_{12})^2=0$,
so $C_{34}^{(2,1)} = 0$ and
\eq
\begin{aligned}
\det G
&= v_{11}v_{22}-v_{12}^2
 = v_{11}+v_{22}-2v_{12}\\
&= -C_{44}^{(2,1)}
 = -|\boldsymbol{v}_1-\boldsymbol{v}_2|^2 \neq 0\,.
\end{aligned}
\en

\paragraph{One denominator ($n = 1$, $a \in \{0,1\}$).}

With $v_2^{\rm aux} = (1,\boldsymbol{e}_2)$,
$v_3^{\rm aux} = (1,\boldsymbol{e}_3)$, and
$v_4^{\rm aux} = (1,(1-a)\boldsymbol{e}_1)$,
the Gram matrix is
\eq
G = \begin{pmatrix}
  v_{11} & 1 & 1 & 1 \\
      1 & 0 & 1 & 1 \\
      1 & 1 & 0 & 1 \\
      1 & 1 & 1 & a
\end{pmatrix}\,.
\label{eq:G_n1}
\en
Its determinant and cofactors are
\eq
  \det G = 2a-3+(2-a)v_{11}
  = \begin{cases}
      v_{11}-1 = -\boldsymbol{v}_1^2\,, & a = 1\,,\\
      -1\,, & a = 0\ (v_{11}=1)\,,
    \end{cases}
  \label{eq:detG_n1}
\en
\eq
\begin{aligned}
  C_{11}^{(1,a)} &= 2-a\,, \qquad
  C_{12}^{(1,a)} = C_{13}^{(1,a)} = a-1\,, \qquad
  C_{14}^{(1,a)} = -1\,,\\
  C_{22}^{(1,a)} &= C_{33}^{(1,a)} = 2-a-v_{11}\,, \qquad
  C_{23}^{(1,a)} = 0\,,\\
  C_{24}^{(1,a)} &= C_{34}^{(1,a)} = v_{11}-1\,, \qquad
  C_{44}^{(1,a)} = 2-v_{11}\,.
\end{aligned}
\label{eq:cof_n1}
\en
Substituting $n = 1$, $a = 1$, $\det G = v_{11}-1$,
$C_{11}^{(1,1)} = 1$, $C_{14}^{(1,1)} = -1$, and
$\sum_{r,t=2}^4 C_{rt}^{(1,1)} = 1+\det G$
into Eq.~\eqref{eq:integrated_quad} directly yields
Eq.~\eqref{eq:sector_one_ind_quad}.

\section{Equivalence with the LWZ partial-fractioning lemma}
\label{app:lwz}

In this appendix we prove that whenever the spatial parts of
the external momenta satisfy the linear
dependence~\eqref{eq:spatial_dependence_def},
\eq
  \sum_{i=1}^{n} \lambda_i \boldsymbol{v}_i
  = \boldsymbol{0}, \qquad \Lambda := \sum_{i=1}^{n} \lambda_i \neq 0
  \,,
\label{eq:lwz_dep_app}
\en
the linear Gram-matrix relation~\eqref{eq:rn_resolved_linear_den}
reproduces the rotationally
invariant partial-fractioning identity~\eqref{eq:LWZ_lemma_general} of
Ref.~\cite{Lyubovitskij:2021ges} and provides closed-form expressions
for the normalized weights $\lambda_i/\Lambda$ in terms of
the Gram-matrix cofactors $C_{ij}^{(n,a)}$.

Since $v_1,\ldots,v_n$ are linearly independent four-vectors in
$\mathbb{R}^{1,3}$ while their spatial parts obey a single linear
relation~\eqref{eq:lwz_dep_app}, the spatial rank is
$a = n - 1$ (with $2 \leq n \leq 4$). For $n=2,3$, setting $a=n-1$ in the cofactor row-sum identity~\eqref{eq:aux_rank_rowsums} gives
\eq 
  \sum_{r=1}^{4} C_{ir}^{(n,n-1)} = C_{i4}^{(n,n-1)} \quad (1 \leq i \leq n) \,,
  \qquad
\sum_{r=1}^{4} C_{sr}^{(n,n-1)} = 0 \quad (n + 1 \leq s \leq 4)  \,.
\label{eq:lwz_rowsums}
\en
Substituting Eq.~\eqref{eq:lwz_rowsums} into the general linear propagator
relation~\eqref{eq:rn_resolved_linear_den},
the sum over auxiliary rows
$n+1 \leq r \leq 4$ on the left-hand side vanishes identically, leaving
\begin{equation}
  (\det G)\,\Delta_k(v_1,\ldots,v_n)
  = \sum_{i=1}^{n} C_{i4}^{(n,n-1)}\,
  \Delta_k(v_1,\ldots,\widehat{v}_i,\ldots,v_n)
   \,.
\label{eq:lwz_cof_rel}
\end{equation}
Notice that for $n = 4$ ($a = 3$), there are no auxiliary vectors
and Eq.~\eqref{eq:lwz_cof_rel} takes the same form with $C_{i4}^{(n,n-1)}$
replaced by $\sum\limits_{r=1}^{4} C_{ir}^{(4,3)}$. To unify both cases, define
the unnormalized weights
\eq
  w_i := \sum_{r=1}^{4} C_{ir}^{(n,n-1)} = \begin{cases}
    \sum\limits_{r=1}^{4} C_{ir}^{(4,3)}  \,, & n = 4,\ a = 3 \,, \\
    C_{i4}^{(n,n-1)}, & n \in \{2,3\},\ a = n - 1 \,. \end{cases}
\label{eq:wi_def}
\en

We now verify that the coefficients $w_i$ satisfy the same
defining relations~\eqref{eq:lwz_dep_app} as $\lambda_i$.
Using the definition~\eqref{eq:wi_def},
Eq.~\eqref{eq:rn_cofactor_projection} takes the form
\eq
\sum_{i=1}^n w_i v_i=(\det G)e_0\,.
\en
Its temporal and spatial components yield, respectively,
\eq
\label{eq:wi_sum}
\sum_{i=1}^n w_i=\det G\neq0\,,
\qquad
\sum_{i=1}^n w_i\boldsymbol v_i=\boldsymbol0\,.
\en
Since the spatial rank is $a=n-1$, the linear dependence
among the spatial parts of the external vectors is unique
up to an overall factor. Consequently,
\eq
\frac{\lambda_i}{\Lambda}
=\frac{w_i}{\displaystyle\sum_{j=1}^n w_j}
=\frac{w_i}{\det G}\,.
\en

Substituting this ratio into Eq.~\eqref{eq:lwz_cof_rel} directly
recovers Eq.~\eqref{eq:LWZ_lemma_general} with explicit cofactor weights:
\eq
\frac{\lambda_i}{\Lambda}
=\frac{\displaystyle\sum_{r=1}^{4}C_{ir}^{(n,n-1)}}{\det G}
=
\begin{cases}
\dfrac{\displaystyle\sum_{r=1}^{4}C_{ir}^{(4,3)}}{\det G}\,,
& n=4,\ a=3\,,\\[3mm]
\dfrac{C_{i4}^{(n,n-1)}}{\det G}\,,
& n=2,3,\ a=n-1\,.
\end{cases}
\label{eq:lwz_weights_explicit}
\en
In particular, Eq.~\eqref{eq:lwz_weights_explicit} yields
Eqs.~\eqref{eq:sector_four_linear}, \eqref{eq:sector_three_dep_linear},
and~\eqref{eq:sector_two_dep_linear} for four, three, and two denominators,
respectively.

\section{Schur-complement derivation for arbitrary \texorpdfstring{$N$}{N}}
\label{app:schur_general_N}

In this appendix we provide the complete step-by-step algebraic derivation
of Eqs.~\eqref{eq:G_aux_inv_general_N}--\eqref{eq:general_N_dim_shift}
for an arbitrary number $N$ of external momenta in the maximal
independent spatial configuration $a = n \le M = \max(3, N-1)$.

\paragraph{1. Exact inverse of the auxiliary Gram block.}
For $a = n$, the last auxiliary vector is $v_{M+1}^{\rm aux} = e_0$,
so that the bottom-right entry of the $m' \times m'$ auxiliary Gram
matrix ($m' := M + 1 - n \ge 1$) equals $a - n + 1 = 1$.
For $m' = 1$, $G_{\rm aux} = (1)$ and $G_{\rm aux}^{-1} = (1)$ trivially.
For $m' \ge 2$, the matrix $G_{\rm aux}$ and its proposed inverse
$H := G_{\rm aux}^{-1}$ read
\begin{equation}
G_{\rm aux} =
\begin{pmatrix}
0 & 1 & \cdots & 1 & 1 \\
1 & 0 & \cdots & 1 & 1 \\
\vdots & \vdots & \ddots & \vdots & \vdots \\
1 & 1 & \cdots & 0 & 1 \\
1 & 1 & \cdots & 1 & 1
\end{pmatrix}\,,
\qquad
H =
\begin{pmatrix}
-I_{m'-1} & \mathbf{1}_{m'-1} \\
\mathbf{1}_{m'-1}^{\rm T} & 2 - m'
\end{pmatrix}\,,
\label{eq:appD_Gaux_H}
\end{equation}
where $I_{m'-1}$ is the $(m'-1)\times(m'-1)$ identity matrix and
$\mathbf{1}_{m'-1} = (1,\ldots,1)^{\rm T}$. Direct matrix multiplication
verifies that $G_{\rm aux} H = I_{m'}$:
\begin{itemize}
\item For row $1 \le r \le m'-1$ and column $1 \le s \le m'-1$,
\begin{equation}
(G_{\rm aux} H)_{rs} = \sum_{t=1}^{m'-1} (1 - \delta_{rt})(-\delta_{ts})
+ 1 \cdot 1 = -(1 - \delta_{rs}) + 1 = \delta_{rs}\,.
\end{equation}
\item For row $1 \le r \le m'-1$ and column $m'$,
\begin{equation}
(G_{\rm aux} H)_{r,m'} = \sum_{t=1}^{m'-1} (1 - \delta_{rt}) \cdot 1
+ 1 \cdot (2 - m') = (m' - 2) + (2 - m') = 0\,.
\end{equation}
\item For row $m'$ and column $1 \le s \le m'-1$,
\begin{equation}
(G_{\rm aux} H)_{m',s} = \sum_{t=1}^{m'-1} 1 \cdot (-\delta_{ts})
+ 1 \cdot 1 = -1 + 1 = 0\,.
\end{equation}
\item For the bottom-right entry $(m',m')$,
\begin{equation}
(G_{\rm aux} H)_{m',m'} = \sum_{t=1}^{m'-1} 1 \cdot 1
+ 1 \cdot (2 - m') = (m' - 1) + (2 - m') = 1\,.
\end{equation}
\end{itemize}
Hence $G_{\rm aux}^{-1} = H$ holds identically for every $m' \ge 1$.

\paragraph{2. Contraction with the unit vector and Schur complement.}
Multiplying $G_{\rm aux}^{-1}$ by the $m'$-component column vector
of ones $\mathbf{1}_{m'} = (\mathbf{1}_{m'-1}^{\rm T}, 1)^{\rm T}$ gives
\begin{equation}
G_{\rm aux}^{-1}\mathbf{1}_{m'}
= \begin{pmatrix}
-I_{m'-1}\mathbf{1}_{m'-1} + \mathbf{1}_{m'-1} \\
\mathbf{1}_{m'-1}^{\rm T}\mathbf{1}_{m'-1} + (2 - m')
\end{pmatrix}
= \begin{pmatrix}
\mathbf{0}_{m'-1} \\
(m' - 1) + 2 - m'
\end{pmatrix}
= \begin{pmatrix}
\mathbf{0}_{m'-1} \\
1
\end{pmatrix}\,,
\label{eq:appD_Gaux_inv_1}
\end{equation}
which immediately implies the $M$-independent scalar identity
\begin{equation}
\mathbf{1}_{m'}^{\rm T} G_{\rm aux}^{-1} \mathbf{1}_{m'} = 1\,.
\label{eq:appD_1Gaux1}
\end{equation}
Since all entries of the coupling block $J_{n \times m'} = \mathbf{1}_n\mathbf{1}_{m'}^{\rm T}$
equal unity, it follows that
\begin{equation}
J_{n \times m'} G_{\rm aux}^{-1} \mathbf{1}_{m'} = \mathbf{1}_n\,,
\qquad
J_{n \times m'} G_{\rm aux}^{-1} J_{m' \times n}
= \mathbf{1}_n \bigl(\mathbf{1}_{m'}^{\rm T} G_{\rm aux}^{-1} \mathbf{1}_{m'}\bigr)
\mathbf{1}_n^{\rm T} = \mathbf{1}_n \mathbf{1}_n^{\rm T}\,.
\label{eq:appD_JGauxJ}
\end{equation}
Recalling from Eq.~\eqref{eq:scalar_product_d} that
$(G_{\rm ext})_{ij} = v_i \cdot v_j = 1 - \boldsymbol{v}_i \cdot \boldsymbol{v}_j
= 1 - (\boldsymbol{G}_{\rm ext})_{ij}$, the Schur complement of
$G_{\rm aux}$ in the $(M+1)\times(M+1)$ Gram matrix $G$ becomes
\begin{equation}
S := G_{\rm ext} - J_{n \times m'} G_{\rm aux}^{-1} J_{m' \times n}
= G_{\rm ext} - \mathbf{1}_n \mathbf{1}_n^{\rm T} = -\boldsymbol{G}_{\rm ext}\,.
\label{eq:appD_schur}
\end{equation}
For $a = n$, the spatial vectors $\boldsymbol{v}_1,\ldots,\boldsymbol{v}_n$
are linearly independent, so $\boldsymbol{G}_{\rm ext}$ is positive-definite
and invertible, ensuring $\det G = (\det G_{\rm aux})\det(-\boldsymbol{G}_{\rm ext}) \neq 0$.

\paragraph{3. Evaluation of the quadratic form $\Delta^{\rm T} G^{-1} \Delta$.}
By the standard block-matrix inversion formula,
\begin{equation}
G^{-1} = \begin{pmatrix}
S^{-1} & -S^{-1} J_{n \times m'} G_{\rm aux}^{-1} \\
-G_{\rm aux}^{-1} J_{m' \times n} S^{-1} &
G_{\rm aux}^{-1} + G_{\rm aux}^{-1} J_{m' \times n} S^{-1} J_{n \times m'} G_{\rm aux}^{-1}
\end{pmatrix}\,.
\label{eq:appD_block_inv}
\end{equation}
Substituting $S^{-1} = -\boldsymbol{G}_{\rm ext}^{-1}$ and partitioning
$\Delta = (\boldsymbol{\Delta}_n^{\rm T}, \mathbf{1}_{m'}^{\rm T})^{\rm T}$
with $(\boldsymbol{\Delta}_n)_i = \Delta_k^{-1}(v_i)$ ($1 \le i \le n$),
we use Eqs.~\eqref{eq:appD_1Gaux1}--\eqref{eq:appD_JGauxJ} to evaluate
$\Delta^{\rm T} G^{-1} \Delta$:
\begin{equation}
\begin{aligned}
\Delta^{\rm T} G^{-1} \Delta
&= \boldsymbol{\Delta}_n^{\rm T}(-\boldsymbol{G}_{\rm ext}^{-1})\boldsymbol{\Delta}_n
+ 2\,\boldsymbol{\Delta}_n^{\rm T}\boldsymbol{G}_{\rm ext}^{-1}\mathbf{1}_n
+ \mathbf{1}_{m'}^{\rm T} G_{\rm aux}^{-1} \mathbf{1}_{m'}
- \mathbf{1}_n^{\rm T}\boldsymbol{G}_{\rm ext}^{-1}\mathbf{1}_n \\
&= 1 - (\mathbf{1}_n - \boldsymbol{\Delta}_n)^{\rm T}
\boldsymbol{G}_{\rm ext}^{-1}(\mathbf{1}_n - \boldsymbol{\Delta}_n) \\
&= 1 - \sum_{i,j=1}^n \bigl(\boldsymbol{G}_{\rm ext}^{-1}\bigr)_{ij}
\bigl(1 - \Delta_k^{-1}(v_i)\bigr)\bigl(1 - \Delta_k^{-1}(v_j)\bigr)\,,
\end{aligned}
\label{eq:appD_quad_expanded}
\end{equation}
which establishes Eq.~\eqref{eq:quad_general_N_schur}.

\paragraph{4. Euclidean projection coefficients and cancellation of $(n-2)$-denominator terms.}
Expanding the product in Eq.~\eqref{eq:appD_quad_expanded},
\begin{equation}
\bigl(1 - \Delta_k^{-1}(v_i)\bigr)\bigl(1 - \Delta_k^{-1}(v_j)\bigr)
= 1 - \Delta_k^{-1}(v_i) - \Delta_k^{-1}(v_j)
+ \Delta_k^{-1}(v_i)\Delta_k^{-1}(v_j)\,,
\end{equation}
multiplying by $\Delta_k(v_1,\ldots,v_n)$, and integrating over
$\mathrm{d}\Omega_k$ using Eq.~\eqref{eq:d_shift_general_N} yields
\begin{equation}
\begin{aligned}
\frac{D-1-n}{D-3}\,I_{1,\ldots,1}^{(m)}(v_1,\ldots,v_n,\varepsilon-1)
&= \left(1 - \sum_{i,j=1}^n \bigl(\boldsymbol{G}_{\rm ext}^{-1}\bigr)_{ij}\right)
I_{1,\ldots,1}^{(m)}(v_1,\ldots,v_n,\varepsilon) \\
&\quad + 2\sum_{i=1}^n \left(\sum_{j=1}^n \bigl(\boldsymbol{G}_{\rm ext}^{-1}\bigr)_{ij}\right)
I_{1,\ldots,1}^{(m_{\,\widehat{i}})}(v_1,\ldots,\widehat{v_i},\ldots,v_n,\varepsilon) \\
&\quad - \sum_{i=1}^n \bigl(\boldsymbol{G}_{\rm ext}^{-1}\bigr)_{ii}\,
I_{1,\ldots,-1,\ldots,1}^{(m)}(v_1,\ldots,v_n,\varepsilon) \\
&\quad - \sum_{i \neq j} \bigl(\boldsymbol{G}_{\rm ext}^{-1}\bigr)_{ij}\,
I_{1,\ldots,1}^{(m_{\,\widehat{i}\,\widehat{j}})}(v_1,\ldots,\widehat{v_i},\ldots,\widehat{v_j},\ldots,v_n,\varepsilon)\,.
\end{aligned}
\label{eq:appD_pre_num_red}
\end{equation}
To eliminate the single-numerator integrals $I_{1,\ldots,-1,\ldots,1}^{(m)}$
via Eq.~\eqref{eq:rn_linear_num}, we express $\beta_{i\ell}^{(n,n)}$
directly in terms of $\boldsymbol{G}_{\rm ext}^{-1}$. For $a = n$,
the Euclidean orthogonality conditions
$\bigl(\boldsymbol{v}_i - \sum_{\ell \neq i}\beta_{i\ell}^{(n,n)}\boldsymbol{v}_\ell\bigr)\cdot\boldsymbol{v}_r = 0$
($r \neq i$) take the form
\begin{equation}
\sum_{\ell \neq i} (\boldsymbol{G}_{\rm ext})_{r\ell}\,\beta_{i\ell}^{(n,n)}
= (\boldsymbol{G}_{\rm ext})_{ri} \qquad (r \neq i)\,.
\label{eq:appD_eucl_orth}
\end{equation}
On the other hand, the matrix inverse identity
$\sum_{\ell=1}^n (\boldsymbol{G}_{\rm ext})_{r\ell}\bigl(\boldsymbol{G}_{\rm ext}^{-1}\bigr)_{\ell i} = \delta_{ri} = 0$
for $r \neq i$ gives
\begin{equation}
\sum_{\ell \neq i} (\boldsymbol{G}_{\rm ext})_{r\ell}
\left(-\frac{\bigl(\boldsymbol{G}_{\rm ext}^{-1}\bigr)_{i\ell}}{\bigl(\boldsymbol{G}_{\rm ext}^{-1}\bigr)_{ii}}\right)
= (\boldsymbol{G}_{\rm ext})_{ri} \qquad (r \neq i)\,,
\label{eq:appD_inv_orth}
\end{equation}
where symmetry of $\boldsymbol{G}_{\rm ext}^{-1}$ and positivity
$\bigl(\boldsymbol{G}_{\rm ext}^{-1}\bigr)_{ii} > 0$ have been used.
Since the principal submatrix $\boldsymbol{G}_{\rm ext}^{(i|i)}$ is invertible,
comparing Eqs.~\eqref{eq:appD_eucl_orth} and~\eqref{eq:appD_inv_orth}
uniquely determines
\begin{equation}
\beta_{i\ell}^{(n,n)}
= -\frac{\bigl(\boldsymbol{G}_{\rm ext}^{-1}\bigr)_{i\ell}}{\bigl(\boldsymbol{G}_{\rm ext}^{-1}\bigr)_{ii}}
\qquad (\ell \neq i)\,,
\label{eq:appD_beta_explicit}
\end{equation}
which is Eq.~\eqref{eq:beta_general_N_indep}. Substituting Eq.~\eqref{eq:appD_beta_explicit}
into Eq.~\eqref{eq:rn_linear_num} gives
\begin{equation}
\begin{aligned}
\bigl(\boldsymbol{G}_{\rm ext}^{-1}\bigr)_{ii}\,
I_{1,\ldots,-1,\ldots,1}^{(m)}(v_1,\ldots,v_n,\varepsilon)
&= \left(\sum_{j=1}^n \bigl(\boldsymbol{G}_{\rm ext}^{-1}\bigr)_{ij}\right)
I_{1,\ldots,1}^{(m_{\,\widehat{i}})}(v_1,\ldots,\widehat{v_i},\ldots,v_n,\varepsilon) \\
&\quad - \sum_{\ell \neq i} \bigl(\boldsymbol{G}_{\rm ext}^{-1}\bigr)_{i\ell}\,
I_{1,\ldots,1}^{(m_{\,\widehat{i}\,\widehat{\ell}})}(v_1,\ldots,\widehat{v_i},\ldots,\widehat{v_\ell},\ldots,v_n,\varepsilon)\,.
\end{aligned}
\label{eq:appD_num_term}
\end{equation}
Inserting Eq.~\eqref{eq:appD_num_term} into Eq.~\eqref{eq:appD_pre_num_red},
the $(n-2)$-denominator integrals $I_{1,\ldots,1}^{(m_{\,\widehat{i}\,\widehat{j}})}$
cancel identically between the third and fourth lines, while the
$(n-1)$-denominator coefficient simplifies from $2 - 1 = 1$,
directly yielding Eq.~\eqref{eq:general_N_dim_shift}.

\section{\texorpdfstring{$\varepsilon$}{epsilon}-expansions of basic master integrals}
\label{app:eps_expansions}
\paragraph{One-denominator master integrals ($n = 1$, $a = 1$).}

For a single propagator with $v_1 = (1, \boldsymbol{v}_1)$ and
$v_{11} = v_1^2 = 1 - \boldsymbol{v}_1^2 \geq 0$, integrating Eq.~\eqref{eq:measure}
over $\theta_1 \in [0,\pi]$ gives~\cite{Somogyi:2011ir,Lyubovitskij:2021ges}
\begin{align}
  I_1^{(1)}(v_1, \varepsilon) &= \frac{\Omega_{D-3}}
  {\Omega_{D-4}} \int_{0}^{\pi} \mathrm{d}\theta_1
  \, \frac{\sin^{1-2\varepsilon}\theta_1}
  {1 - |\boldsymbol{v}_1|\cos\theta_1} \nonumber \\
&= \frac{2\pi}{1 - 2\varepsilon} \,
  {}_2F_1\!\left(\frac{1}{2}, 1; \frac{3}{2} - \varepsilon; 1 - v_{11}\right) \nonumber \\
&= \frac{2\pi}{1 - 2\varepsilon} \, v_{11}^{-\varepsilon}
\, {}_2F_1\!\left(\frac{1}{2} - \varepsilon, 1 - \varepsilon; \frac{3}{2}
- \varepsilon; 1 - v_{11}\right) \,.
\label{eq:I1_massive}
\end{align}
In the massless limit $v_{11} \to 0$ ($|\boldsymbol{v}_1| \to 1$),
Eq.~\eqref{eq:I1_massive} reduces to the single pole
\eq 
I_1^{(0)}(v_1, \varepsilon) = -\frac{\pi}{\varepsilon},
\label{eq:I1_massless}
\en
which is exact in $\varepsilon$. For $v_{11} > 0$,
expanding Eq.~\eqref{eq:I1_massive} around $\varepsilon = 0$
with $\beta_1 := |\boldsymbol{v}_1| = \sqrt{1 - v_{11}}$ gives
\begin{align}
  I_1^{(1)}(v_1, \varepsilon) &= \frac{\pi}{\beta_1}
  \ln\!\left(\frac{1 + \beta_1}{1 - \beta_1}\right)
+ \varepsilon \frac{\pi}{\beta_1} \left[
\operatorname{Li}_2\!\left(\frac{2\beta_1}{1 + \beta_1}\right)
- \operatorname{Li}_2\!\left(-\frac{2\beta_1}{1 - \beta_1}\right)
+ 2\ln\!\left(\frac{1 + \beta_1}{1 - \beta_1}\right)
\right] \nonumber \\
&\quad + \mathcal{O}(\varepsilon^2).
\label{eq:I1_massive_exp}
\end{align}
Applying the dimensional-shift identity~\eqref{eq:sector_one_ind_quad} 
with $\det G = 1 - v_{11} = \beta_1^2$ to
Eqs.~\eqref{eq:I1_massive} and~\eqref{eq:I1_massless}
immediately reproduces
$I_1^{(0)}(v_1, \varepsilon - 1) = - \pi/(\varepsilon - 1)$
and the contiguity relation for ${}_2F_1$.

\paragraph{Two-denominator master integrals ($n = 2$, $a = 2$).}

For two linearly independent spatial directions ($a = 2$),
the two-denominator integral $I_{1,1}^{(m)}(v_1,v_2,\varepsilon)$
is invariant under $\varepsilon \to \varepsilon - 1$ up to
lower-denominator terms, as shown by Eq.~\eqref{eq:sector_two_ind_quad} with
$\det G = -(v_{11}v_{22} - v_{12}^2)$. In the doubly massless sector
($m = 0$, $v_{11} = v_{22} = 0$, $v_{12} = 1 - \cos\theta_{12}$),
the all-order result is~\cite{Somogyi:2011ir,Lyubovitskij:2021ges}
\begin{align}\label{eq:I11_1mass}
  I_{1,1}^{(0)}(v_1, v_2, \varepsilon)
&= -\frac{2\pi}{\varepsilon (v_{12}/2)}
 \left(\frac{v_{12}}{2}\right)^{-\varepsilon}
 \, {}_2F_1\!\left(-\varepsilon, -\varepsilon;
 1 - \varepsilon; 1 - \frac{v_{12}}{2}\right) \nonumber \\
&= \frac{4\pi}{v_{12}} \left[
-\frac{1}{\varepsilon} + \ln\!\left(\frac{v_{12}}{2}\right)
+ \varepsilon \left( \operatorname{Li}_2\!\left(1 - \frac{v_{12}}{2}\right)
- \frac{1}{2}\ln^2\!\left(\frac{v_{12}}{2}\right) \right)
+ \mathcal{O}(\varepsilon^2)
\right].
\end{align}
In the singly massive sector ($m = 1$, $v_{11} = 0$, $v_{22} > 0$),
\begin{align}\label{eq:I11_1mas}
I_{1,1}^{(1)}(v_1, v_2, \varepsilon) &= \frac{\pi}{v_{12}} \biggl[
-\frac{1}{\varepsilon} + \ln\!\biggl(\frac{v_{12}^2}{v_{22}}\biggr)
+ \varepsilon \biggl(
2\operatorname{Li}_2\!\biggl(1 - \frac{v_{12}}{v_{22}}\biggr)
+ \frac{1}{2}\ln^2\!\biggl(\frac{v_{12}^2}{v_{22}}\biggr) \nonumber\\
&- \operatorname{Li}_2\!\biggl(1 - \frac{v_{22}}{(1+\beta_2)^2}\biggr)
- \operatorname{Li}_2\!\biggl(1 - \frac{v_{22}}{(1-\beta_2)^2}\biggr)
\biggr)
+ \mathcal{O}(\varepsilon^2) \biggr]\,,
\end{align}
where $\beta_2 = \sqrt{1 - v_{22}}$.
Together with the doubly massive integral
$I_{1,1}^{(2)}(v_1,v_2,\varepsilon)$~\cite{vanNeerven:1985xr,Somogyi:2011ir,Lyubovitskij:2021ges}
and the three-denominator master integrals~\cite{Lyubovitskij:2021ges,Haug:2022hkr},
Eqs.~\eqref{eq:I0_master}-\eqref{eq:I11_1mas} complete the basis
required to evaluate any reduced angular integral up to $n = 4$ denominators.

\paragraph{Three-denominator master integrals ($n = 3$, $a = 3$).}
For three linearly independent spatial directions ($a = 3$),
the three-denominator integral $I_{1,1,1}^{(m)}(v_1,v_2,v_3,\varepsilon)$ has been expressed in terms of $\varepsilon$. In the triply massless sector ($m=0$) with linearly independent
spatial parts ($n=a=3$), the dimensionally shifted integral
\eq
  I_{1,1,1}^{(0)}(v_1,v_2,v_3,\varepsilon-1)
  =\int\mathrm d\Omega_k\,
   \Delta_k(v_1)\,\Delta_k(v_2)\,\Delta_k(v_3)\Big|_{D=6-2\varepsilon}
\label{eq:I111_shift_def}
\en
is finite at $\varepsilon=0$. With the choice of axes~\eqref{eq:axes},
$\boldsymbol v_1=(1,0,0)$,
$\boldsymbol v_2=(\cos a,\sin a,0)$ and
$\boldsymbol v_3=(\cos b,\sin b\cos c,\sin b\sin c)$, we find
\eq
\begin{aligned}
  I_{1,1,1}^{(0)}(v_1,v_2,v_3,\varepsilon-1)
  &= \frac{\pi}{\sqrt{-\det G}}\,\biggl[
     \sum_{i=1}^{3}\operatorname{Cl}_2(2\alpha_i)
   + \sum_{(i,j,k)}\operatorname{Cl}_2\!\left(\pi-\alpha_i-\alpha_j+\alpha_k\right)\\
  &\qquad\qquad
   - \operatorname{Cl}_2\!\left(\alpha_1+\alpha_2+\alpha_3-\pi\right)
   \biggr] + \mathcal{O}(\varepsilon)\,,
\end{aligned}
\label{eq:I111_shift}
\en
where the second sum runs over the cyclic permutations of $(1,2,3)$ and
\[\operatorname{Cl}_2(\phi)=-\int_0^{\phi}\mathrm{d}t\,
\ln\left|2\sin\frac{t}{2}\right|.\]
Here $G$ is the Gram matrix~\eqref{eq:gram_matrix} of the completed basis
$\{v_1,v_2,v_3,v_4^{\rm aux}=e_0\}$ of Table~\ref{tab:aux_vectors}, for which
\eq
  -\det G=\det\big(\boldsymbol v_{ij}\big)_{i,j=1}^{3}
  =1-\boldsymbol v_{12}^2-\boldsymbol v_{13}^2-\boldsymbol v_{23}^2
   +2\,\boldsymbol v_{12}\boldsymbol v_{13}\boldsymbol v_{23}
  =\sin^2a\,\sin^2b\,\sin^2c\,,
\label{eq:detG_111}
\en
and $\alpha_i$ are the angles of the spherical triangle spanned by
the unit vectors $\boldsymbol v_1,\boldsymbol v_2,\boldsymbol v_3$,
\eq
  \cos\alpha_i
  =\frac{\boldsymbol v_{jk}-\boldsymbol v_{ij}\,\boldsymbol v_{ik}}
        {\sqrt{\big(1-\boldsymbol v_{ij}^2\big)\big(1-\boldsymbol v_{ik}^2\big)}}\,,
  \qquad \{i,j,k\}=\{1,2,3\}\,,
\label{eq:alpha_111}
\en
so that $\alpha_1=c$. The combination $\alpha_1+\alpha_2+\alpha_3-\pi$ is
the spherical excess, i.e.\ the solid angle subtended by
$\boldsymbol v_1,\boldsymbol v_2,\boldsymbol v_3$.
Geometrically, $\sqrt{-\det G}\;I_{1,1,1}^{(0)}(v_1,v_2,v_3,-1)/(4\pi)$
is the volume of the hyperbolic tetrahedron whose vertices are the
basis vectors of $G$: three ideal vertices $v_1,v_2,v_3$ and one finite
vertex $v_4^{\rm aux}=e_0$. Its dihedral angles are $\alpha_i$ along the
edges joining $e_0$ to $v_i$, and $\frac12(\pi-\alpha_i-\alpha_j+\alpha_k)$
along the edges joining $v_i$ and $v_j$.
Through Eq.~\eqref{eq:d_shift_rank}, with prefactor
$(D-1-a)/(D-3)=-2\varepsilon/(1-2\varepsilon)$ for $a=3$, this integral
contributes to $I_{1,1,1}^{(0)}(v_1,v_2,v_3,\varepsilon)$ starting at
$\mathcal O(\varepsilon)$.

\bibliographystyle{JHEP}
\bibliography{ref}

@article{Lyubovitskij:2021ges,
    author = "Lyubovitskij, Valery E. and Wunder, Fabian and Zhevlakov, Alexey S.",
    title = "{New ideas for handling of loop and angular integrals in D-dimensions in QCD}",
    eprint = "2102.08943",
    archivePrefix = "arXiv",
    primaryClass = "hep-ph",
    doi = "10.1007/JHEP06(2021)066",
    journal = "JHEP",
    volume = "06",
    pages = "066",
    year = "2021"
}

@article{Somogyi:2011ir,
    author = "Somogyi, Gabor",
    title = "{Angular integrals in d dimensions}",
    eprint = "1101.3557",
    archivePrefix = "arXiv",
    primaryClass = "hep-ph",
    reportNumber = "DESY-11-004, SFB-CPP-11-02, LPN11-03",
    doi = "10.1063/1.3615515",
    journal = "J. Math. Phys.",
    volume = "52",
    pages = "083501",
    year = "2011"
}

@book{Sterman_1993, 
    place={Cambridge}, 
    title={An Introduction to Quantum Field Theory}, 
    publisher={Cambridge University Press}, author={Sterman, George}, year={1993}}

@article{Haug:2024yfi,
    author = "Haug, Juliane and Wunder, Fabian",
    title = "{Angular integrals with three denominators via IBP, mass reduction, dimensional shift, and differential equations}",
    eprint = "2410.18177",
    archivePrefix = "arXiv",
    primaryClass = "hep-ph",
    doi = "10.1007/JHEP03(2025)141",
    journal = "JHEP",
    volume = "03",
    pages = "141",
    year = "2025"
}

@article{Haug:2025sre,
    author = "Haug, Juliane and Smirnov, Vladimir A. and Wunder, Fabian",
    title = "{On multi-propagator angular integrals}",
    eprint = "2508.00693",
    archivePrefix = "arXiv",
    primaryClass = "hep-ph",
    doi = "10.1007/JHEP10(2025)001",
    journal = "JHEP",
    volume = "10",
    pages = "001",
    year = "2025"
}

@article{tHooft:1972tcz,
    author = {{'t Hooft}, Gerard and Veltman, M.},
    title = {Regularization and renormalization of gauge fields},
    journal = {Nucl. Phys. B}, volume = {44}, year = {1972},
    pages = {189--213}, doi = {10.1016/0550-3213(72)90279-9}
}

@article{Bern:2002zk,
   author = {Bern, Z. and De Freitas, A. and Dixon, L. and Wong, H. L.},
   title = {Supersymmetric regularization, two-loop QCD amplitudes, and coupling shifts},
   journal = {Phys. Rev. D}, volume = {66}, pages = {085002}, year = {2002},
   doi = {10.1103/PhysRevD.66.085002}, eprint = {hep-ph/0202271},
   archivePrefix = {arXiv}
}

@article{Ellis:2011cr,
    author = "Ellis, R. Keith and Kunszt, Zoltan and Melnikov, Kirill and Zanderighi, Giulia",
    title = "{One-loop calculations in quantum field theory: from Feynman diagrams to unitarity cuts}",
    eprint = "1105.4319",
    archivePrefix = "arXiv",
    primaryClass = "hep-ph",
    reportNumber = "FERMILAB-PUB-11-195-T",
    doi = "10.1016/j.physrep.2012.01.008",
    journal = "Phys. Rept.",
    volume = "518",
    pages = "141--250",
    year = "2012"
}

@article{Smirnov:2024pbj,
    author = "Smirnov, Vladimir A. and Wunder, Fabian",
    title = "{Expansion by regions meets angular integrals}",
    eprint = "2405.13120",
    archivePrefix = "arXiv",
    primaryClass = "hep-ph",
    doi = "10.1007/JHEP08(2024)138",
    journal = "JHEP",
    volume = "08",
    pages = "138",
    year = "2024"
}

@article{Ahmed:2026sxb,
    author = "Ahmed, Taushif and Hasan, Syed Mehedi and Rapakoulias, Andreas",
    title = "{Angular Phase-Space Integrals Are Multiple Polylogarithms}",
    eprint = "2612.26088",
    archivePrefix = "arXiv",
    primaryClass = "hep-ph",
    month = "12",
    year = "2026"
}

@article{Gram:1883,
url = {https://doi.org/10.1515/crll.1883.94.41},
title = {Ueber die Entwickelung reeller Functionen in Reihen mittelst der Methode der kleinsten Quadrate.},
author = {J.P. Gram},
pages = {41--73},
volume = {1883},
number = {94},
journal = {Journal für die reine und angewandte Mathematik},
doi = {doi:10.1515/crll.1883.94.41},
year = {1883},
lastchecked = {2026-12-17}
}

@book{Byckling:1973,
    author = "Byckling, E. and Kajantie, K.",
    title = "{Particle Kinematics}",
    publisher = "John Wiley and Sons",
    address = "London",
    year = "1973",
    isbn = "978-0-471-12885-4"
}

@article{Altarelli:1979ub,
    author = "Altarelli, Guido and Ellis, R. Keith and Martinelli, G.",
    title = "{Large Perturbative Corrections to the Drell-Yan Process in QCD}",
    reportNumber = "MIT-CTP-776",
    doi = "10.1016/0550-3213(79)90116-0",
    journal = "Nucl. Phys. B",
    volume = "157",
    pages = "461--497",
    year = "1979"
}

@article{Anderle:2012rq,
    author = "Anderle, Daniele P. and Ringer, Felix and Vogelsang, Werner",
    title = "{QCD resummation for semi-inclusive hadron production processes}",
    eprint = "1212.2099",
    archivePrefix = "arXiv",
    primaryClass = "hep-ph",
    doi = "10.1103/PhysRevD.87.034014",
    journal = "Phys. Rev. D",
    volume = "87",
    number = "3",
    pages = "034014",
    year = "2013"
}

@article{Haug:2022hkr,
    author = "Haug, Juliane and Wunder, Fabian",
    title = "{The massless single off-shell scalar box integral {\textemdash} branch cut structure and all-order epsilon expansion}",
    eprint = "2211.14110",
    archivePrefix = "arXiv",
    primaryClass = "hep-ph",
    doi = "10.1007/JHEP02(2023)177",
    journal = "JHEP",
    volume = "02",
    pages = "177",
    year = "2023"
}

@article{vanNeerven:1985xr,
    author = "van Neerven, W. L.",
    title = "{Dimensional Regularization of Mass and Infrared Singularities in Two Loop On-shell Vertex Functions}",
    reportNumber = "DO-TH-85-10",
    doi = "10.1016/0550-3213(86)90165-3",
    journal = "Nucl. Phys. B",
    volume = "268",
    pages = "453--488",
    year = "1986"
}

@article{Ahmed:2024pxr,
    author = "Ahmed, Taushif and Hasan, Syed Mehedi and Rapakoulias, Andreas",
    title = "{Phase-space integrals through Mellin-Barnes representation}",
    eprint = "2410.18886",
    archivePrefix = "arXiv",
    primaryClass = "hep-ph",
    doi = "10.1103/xj2h-89q7",
    journal = "Phys. Rev. D",
    volume = "112",
    number = "5",
    pages = "L051903",
    year = "2025"
}

@article{Ahmed:2025yrx,
    author = "Ahmed, Taushif and Hasan, Syed Mehedi and Rapakoulias, Andreas",
    title = "{Angular phase-space integrals with four denominators through Mellin-Barnes}",
    eprint = "2508.15952",
    archivePrefix = "arXiv",
    primaryClass = "hep-ph",
    doi = "10.1007/JHEP11(2025)152",
    journal = "JHEP",
    volume = "11",
    pages = "152",
    year = "2025"
}

@article{Beenakker:1988bq,
    author = "Beenakker, W. and Kuijf, H. and van Neerven, W. L. and Smith, J.",
    title = "{QCD Corrections to Heavy Quark Production in p anti-p Collisions}",
    reportNumber = "PRINT-88-0717 (LEIDEN), ITP-SB-88-13",
    doi = "10.1103/PhysRevD.40.54",
    journal = "Phys. Rev. D",
    volume = "40",
    pages = "54--82",
    year = "1989"
}

\end{document}